\documentclass[10pt,journal,compsoc]{IEEEtran}
\usepackage[utf8]{inputenc}
\usepackage{booktabs}
\usepackage{multirow}
\usepackage{amsmath,amssymb,amsfonts}
\usepackage{graphicx}
\usepackage{xcolor}
\usepackage{url}
\usepackage{algorithm}
\usepackage{orcidlink}
\hypersetup{hidelinks}
\usepackage{algorithmic}
\ifCLASSOPTIONcompsoc
  \usepackage[nocompress]{cite}
\else
  \usepackage{cite}
\fi


\begin{document}

\title{fMRI Emotion Recognition}
\author{Anonymous Authors}

\IEEEtitleabstractindextext{%
\begin{abstract}
Previous studies have shown that observing facial expressions can trigger automatic mimicry and corresponding emotional neural responses. However, it remains unclear whether the emotion-related responses can be reliably decoded from the human cortex and independently validated using neural encoding methods that predict voxel-level brain responses from visual features. To address this question, we propose an integrated decoding-encoding framework for voxel-level emotion prediction. First, we apply four machine learning classifiers, including support vector machines, decision trees, random forests, and multilayer perceptrons, to decode emotions from facial-expression trials in the Natural Scenes Dataset (NSD). We then identify key regions of interest (ROIs) whose emotion decoding performance is significantly above chance. Within these significant ROIs, we construct voxel-level encoding models using the CLIP-derived visual features to verify whether the encoded emotional facial information aligns with the decoding results. The results indicate that some classifiers achieve decoding performance significantly above chance, and the identified significant ROIs demonstrate reliable voxel-level encoding performance for emotional-face stimuli. Furthermore, to quantitatively validate the predictive accuracy of the framework, we compare the brain responses predicted by the encoding models for emotional-face stimuli with observed fMRI activation patterns. The results show a high degree of consistency between the predicted and observed responses, supporting the presence of emotion-specific representations in the visual cortex. Together, our findings demonstrate that viewing emotional faces elicits category-specific neural representations in the human visual cortex, providing neural evidence consistent with the mimicry hypothesis. Our code will be made publicly available on GitHub.
\end{abstract}
}

\author{Feng~Liu$^{\orcidlink{0000-0002-5289-5761}}$,~\IEEEmembership{Senior Member,~IEEE}, Bingyu~Nan$^{\orcidlink{0009-0001-7235-2617}}$, Junhan~Gu$^{\orcidlink{0009-0000-3753-7993}}$,  Yijun~Ge$^{\orcidlink{0000-0002-3117-1414}}$,and Xiaolan~Fu$^{\orcidlink{0000-0002-6944-1037}}$,~\IEEEmembership{Member,~IEEE}
\thanks{This work was supported by National Key Research and Development Program of China (2024YFC3606801), by Shanghai Jiao Tong University 2030 Initiative and by Startup Fund(No.25X010506040) for Young Faculty at SJTU (SFYF at SJTU). (\emph{Primary Corresponding author: Prof. Feng Liu and Corresponding author Prof. Yijun Ge})}

\thanks{Prof.Feng Liu ,Junhan Gu Prof. Yijun Ge and Prof.Xiaolan Fu are with
School of Psychology, Shanghai Jiao Tong University, Shanghai 200030, China. (e-mail: liu.feng@sjtu.edu.cn;yijun.ge@sjtu.edu.cn).
Bingyu Nan is with the School of Computer Science and Engineering, Central South University,  Changsha 410083, China. (e-mail: 261801006@csu.edu.cn).
}
\thanks{Manuscript received Oct. 15, 2026; revised August XX, 2026.}}
\markboth{IEEE TRANSACTIONS ON PATTERN ANALYSIS AND MACHINE INTELLIGENCE,~Vol.~XX, No.~XX, Oct.~2027}%
{Shell \MakeLowercase{\textit{Feng Liu et al.}}: fMRI Emotion Recognition}
\maketitle
\IEEEdisplaynontitleabstractindextext
\IEEEpeerreviewmaketitle

\section{Introduction}

\begin{figure}[!htp]
    \centering
    \includegraphics[width=0.8\linewidth]{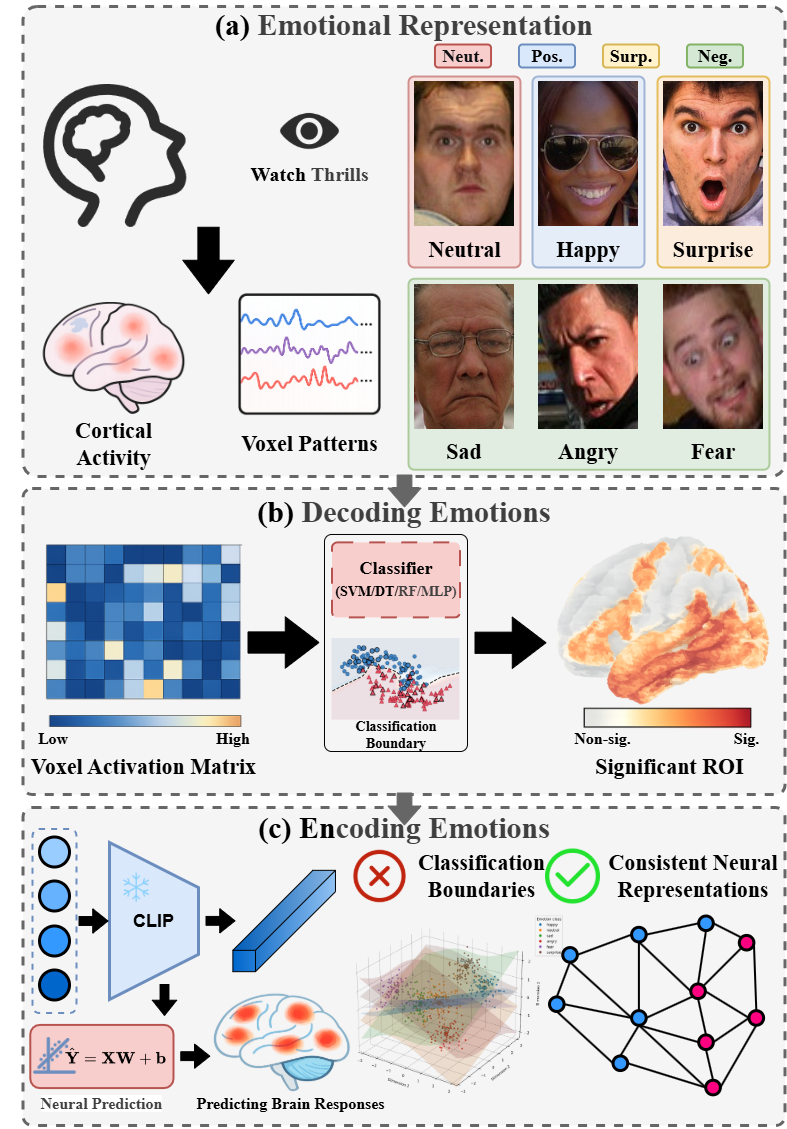}
\caption{Conceptual illustration for identifying and validating emotion-specific cortical representations elicited by facial expressions. (a) When participants view faces expressing different emotions, these stimuli elicit voxel patterns distributed across the cortex. (b) Emotion decoding identifies cortical regions in which multivoxel response patterns discriminate among different emotion categories. (c) Encoding models using emotion-aware CLIP features predict responses within decoding-significant ROIs, linking decoding effects to predictable emotion-specific representations and providing convergent neural evidence for the mimicry hypothesis.}
\label{fig:jiaotu}
\end{figure}

Humans are able to quickly infer others’ emotional states from facial expressions. This process is typically accompanied by spontaneous facial mimicry and emotional contagion—that is, observing a particular emotional expression triggers facial and experiential responses similar to those associated with the observed emotion. Behavioral and electrophysiological studies provide substantial evidence for this correspondence\cite{lemau2021expressionvariability, cowen2021sixteenexpressions, goel2024facecontext}. Consequently, the mimicry hypothesis predicts that observing different emotional expressions should elicit distinguishable internal states and corresponding emotion-specific patterns of neural activity. However, it remains unclear whether emotional-face stimuli embedded in natural visual scenes elicit stable, category-specific neural representations in the human cortex\cite{kim2021contrastivefer, lee2023latentofer, yang2024clef, zhao2021efficientface, zou2022fewshotfer}.

Neuroimaging studies have identify a widespread neural network involved in facial expression processing, encompassing visual, temporal, limbic, insular, and prefrontal regions\cite{liu2022emotionalfacesv1, higgins2021semanticdisentanglement, quianquiroga2023midfusiform}. However, traditional activation-based analyses primarily reveal which regions respond more strongly to emotional faces but fail to determine whether these distributed activity patterns contain sufficient information to distinguish among different emotional categories. Therefore, researchers use multivoxel pattern analysis to decode emotional polarity and discrete emotional states from functional magnetic resonance imaging (fMRI) responses\cite{yang2024braindecodes, takagi2023latentdiffusionbrain}. Kragel and LaBar demonstrate that positive and negative emotions can be distinguished using distributed whole-brain patterns\cite{kragel2016decoding}. Subsequently, Saarimaki et al. further demonstrate that even after controlling for low-level visual features, brain activity patterns still yield decoding accuracy above the chance level\cite{saarimaki2016discrete}. These findings suggest that neural representations evoked by emotional-face stimuli may carry specific information about emotional concepts. Nevertheless, most previous studies use simplified experimental stimuli and merely demonstrate that decoding performance exceeds the chance level\cite{kneeland2025nsdimagery}.

Encoding models, by learning the mapping between stimulus features and voxel-level brain responses, offer a complementary approach to addressing this limitation\cite{wang2023clipbrain, conwell2024inductivebiases, doerig2025llmbrain}. Early encoding studies based on hand-designed visual descriptors successfully predict responses in the early visual cortex and scene-selective cortical regions\cite{kay2008identifying, NeuroImage2011Naselaris}, while subsequent deep neural network models reveal correspondences between hierarchical visual representations and the organizational structure of the human ventral visual pathway\cite{yamins2014performance}. CLIP learns high-level visual representations through image-language contrastive learning, capturing not only object and scene information but also semantic and emotional attributes\cite{icml2021Radford, li2022blip}. Previous studies show that CLIP features can predict responses in higher-order visual cortex and reproduce some features of the spatial organization of category-selective cortical regions\cite{wang2023better}. These characteristics make CLIP a suitable semantic model for testing whether cortical regions identified through emotion decoding contain predictable representations consistent with the semantics of facial emotions\cite{conwell2024large, fang2022cliprobustness, scotti2023mindeye, scotti2024mindeye2}.

In this study, we propose CLIP-NeuroPredict, a two-stage decoding-encoding framework for investigating neural representations evoked by emotional-face stimuli in natural scenes. In the decoding phase, we use four machine learning methods to identify regions of interest (ROIs) with significant emotional discriminative power based on facial expression trials from the NSD dataset; subsequently, in the encoding phase, we use CLIP’s visual semantic features to construct voxel-level predictive models for these significant brain regions and examine the predictability of their responses by comparing predictions with observed fMRI responses.

In summary, our main contributions are as follows:
\begin{itemize}
    \item We use emotional-face trials extracted from the NSD to establish a region-of-interest (ROI)-based multivoxel emotion decoding paradigm, and identify cortical regions with stable decoding performance above the chance level through cross-subject permutation tests and FDR correction.

    \item We propose the CLIP-NeuroPredict framework, a unified decoding-encoding pipeline: first, we identify emotion-discriminative ROIs through multivoxel decoding; then, we construct emotion-condition-specific, voxel-level encoding models that map CLIP features to fMRI responses to assess whether neural responses within these ROIs can be systematically predicted from semantic representations of emotional-face stimuli.

    \item Our experiments reveal a set of 12 emotion-discriminative ROIs consistently identified by both SVM and MLP. Under positive, negative, and neutral conditions, both ViT-32 (CLIP) and ResNet50 (CLIP) produce numerous significant voxel-level predictions after FDR correction.
\end{itemize}

\begin{figure*}[!t]
    \centering
    \includegraphics[width=0.9\linewidth]{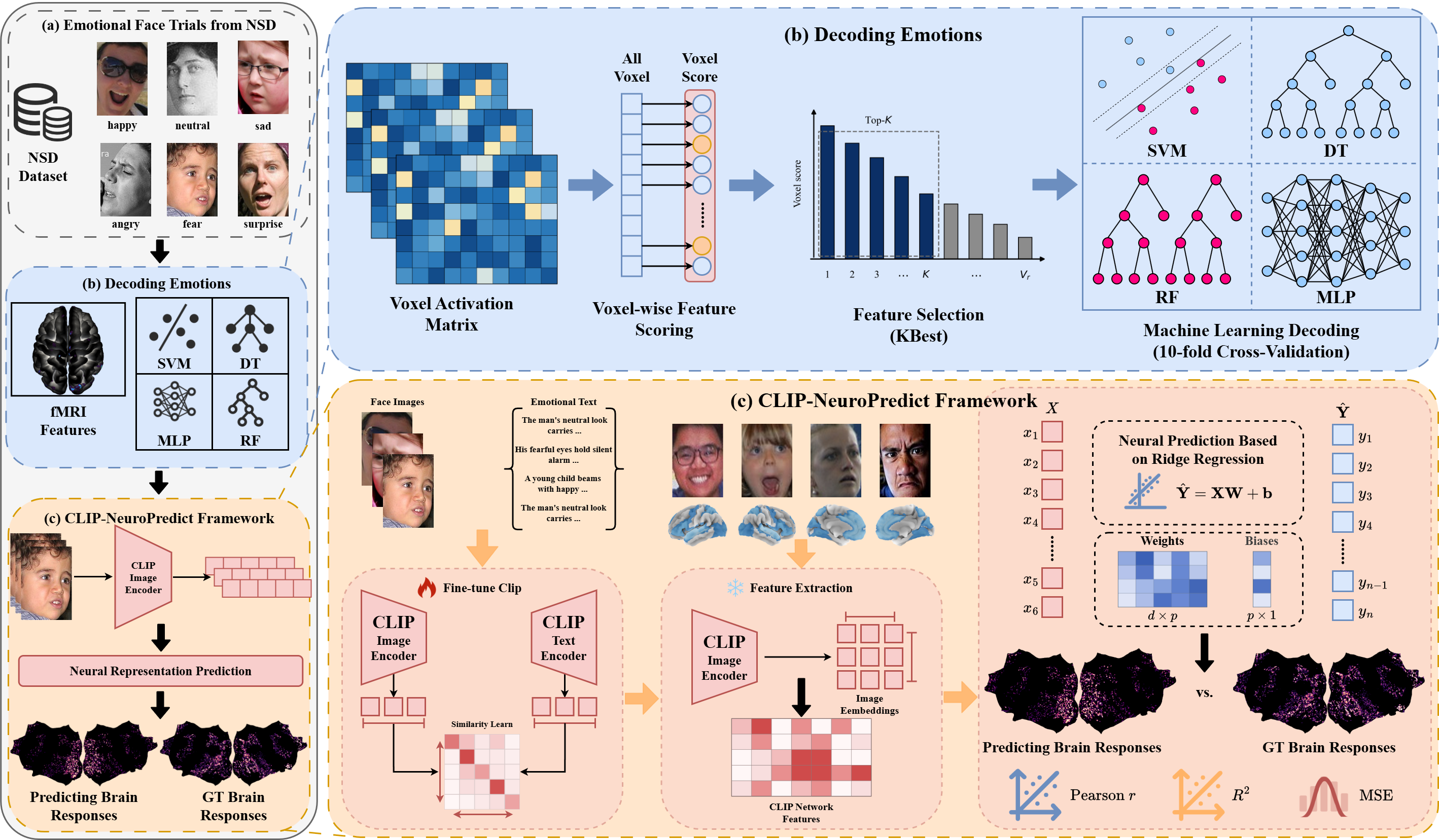}
\caption{Overview of the proposed CLIP-NeuroPredict framework. (a) Emotional-face trials and their corresponding fMRI responses are extracted from the NSD to construct ROI-level voxel representations. (b) Multiple machine-learning decoders are used to identify cortical ROIs containing reliable emotion-discriminative information. (c) Emotion-aware CLIP representations are then mapped to voxel-level responses through neural encoding, and the predicted activations are compared with the observed brain responses to validate the emotion-related representations identified through decoding.
}
\label{fig:jiegou}
\end{figure*}

\section{Methods}
This section first introduces the dataset and preprocessing workflow, then describes ROI-level emotion decoding and model settings, and finally presents the CLIP-NeuroPredict framework. The overall framework is shown in Fig.~\ref{fig:jiegou}.

\subsection{Datasets}
All analyses are conducted using the NSD\cite{allen2022nsd}. The original stimuli consist of color images of natural scenes from the MS COCO dataset. To focus on neural representations evoked by emotional-face stimuli, we screen approximately 3,000 distinct images and select only trials containing clearly visible, front-facing faces\cite{lee2023latentofer, nguyen2023micronbert, yang2024clef}. We consider two emotion annotation schemes\cite{li2023intensityaware, zhang2024opensetfer, CVPR2023wang_DFER, wu2026facialr1}. The fine-grained scheme includes six emotion categories: happiness, sadness, anger, fear, neutral, and surprise. The coarse-grained scheme groups labels into three emotion categories: positive, negative, and neutral. Trial sequences are aligned with the behavioral and image label files using recorded sequence IDs. Image IDs are also retained to ensure that the same stimuli can be used in subsequent CLIP-based encoding analyses. Trials with missing or invalid emotion labels are excluded from the corresponding analyses\cite{zheng2023gaave, she2021dmue, wu2023lanet, lee2025nlafer}.

\begin{figure}[!htbp]
    \centering
    \includegraphics[width=0.94\columnwidth,trim={0bp 100bp 1195bp 75bp},clip]{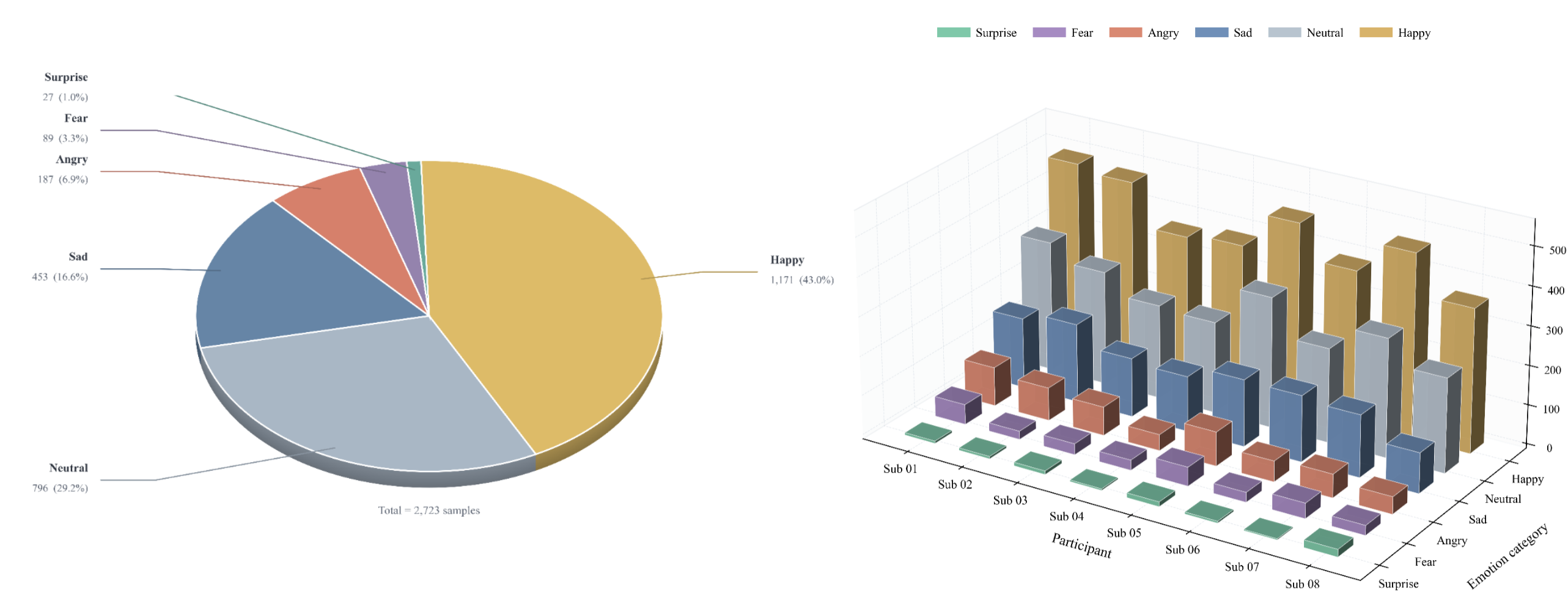}\par
    \includegraphics[width=0.94\columnwidth,trim={1370bp 0bp 0bp 0bp},clip]{Figures/emotion_distribution.png}
\caption{Facial-emotion sample counts overall (top) and across eight participants (bottom).}
\label{fig:emotion_distribution}
\end{figure}

Figure~\ref{fig:emotion_distribution} shows 2,723 emotion-labeled samples, dominated by happy (43.0\%) and neutral (29.2\%); surprise accounts for 1.0\%. This pattern is similar across participants.

\subsection{Regions of Interests}

To analyze neural representations evoked by emotional-face stimuli at the regional level, this study uses the HCPex 22 system atlas to define cortical regions of interest (ROIs)\cite{huang2022hcpex}. For each participant, the HCPex atlas is aligned with the fMRI data using nearest-neighbor resampling when their resolutions differ, preserving discrete ROI labels.

For each ROI, a binary mask is generated based on the atlas label and extracts the $\beta$ response values for all voxels within that mask for emotional-face trial. Thus, for ROI $r$ of subject $s$, a trial-level multivoxel response matrix is obtained:
\begin{equation}
X_{s,r} \in \mathbb{R}^{N_s \times V_r}
\end{equation}
where $N_s$ denotes the number of emotional-face trials included in the analysis for subject $s$, and $V_r$ denotes the number of voxels within ROI $r$. Each row of the matrix corresponds to a multi-voxel activation pattern evoked by an emotional-face trial. The corresponding emotion label vector is represented as:
\begin{equation}
y_s \in \{1,\dots,C\}^{N_s},
\end{equation}
where $C$ denotes the number of emotion categories in the current task.

\subsection{Decoding Emotions}

The first stage identifies significant ROIs containing facial-emotion information that can be reliably decoded. For ROI $r$ of subject $s$, the multivoxel response matrix $X_{s,r}$ for the emotional-face trials is extracted, and the corresponding emotional label vector $y_s$ is used as the supervisory signal. This study employs four classifiers—SVM, DT, RF, and MLP—for ROI-level emotion decoding\cite{cortes1995support, breiman2017classification, breiman2001random, rumelhart1986learning}. The decoding process is expressed as:
\begin{equation}
\hat{y}_{s,r}^{(m)}=f_m(X_{s,r}),
\end{equation}
where $m$ denotes the classification model. The models are evaluated using hierarchical 10-fold cross-validation; in each fold, standardization and the selection of the top 800 voxels based on ANOVA $F$-statistics are performed exclusively using the training set to avoid data leakage.

This study uses UAR as the primary decoding metric. For model $m$, ROI $r$, and subject $s$, the decoding effect relative to the chance level is defined as:
\begin{equation}
d_{s,r}^{(m)}=\mathrm{UAR}_{s,r}^{(m)}-\pi,
\end{equation}
where $\pi=1/C$ is the theoretical chance level, and $C$ is the number of emotion categories.

ACC, macro-F1 (F1), UAR, and UF1 are evaluated using 10 random seeds. Scores are averaged across runs for each participant and reported as mean $\pm$ standard deviation across eight participants.

Significant ROIs are selected at the group level separately for each model. For a given model $m$ and ROI $r$, the cross-subject mean decoding effect is first calculated as:
\begin{equation}
\bar{d}_{r}^{(m)}=\frac{1}{S}\sum_{s=1}^{S}d_{s,r}^{(m)}.
\end{equation}
A null distribution is then constructed using a one-tailed sign-reversal test. In each permutation, the sign of each subject’s effect is randomly reversed:
\begin{equation}
\bar{d}_{r,b}^{(m)}=\frac{1}{S}\sum_{s=1}^{S}\epsilon_{s,b}d_{s,r}^{(m)},\quad \epsilon_{s,b}\in\{-1,1\},
\end{equation}
where $b = 1, \dots, 3000$. The empirical $p$ values are computed as:
\begin{equation}
p_{m,r}=
\frac{\#\{\Delta_{m,r}^{\mathrm{perm}}\ge\Delta_{m,r}\}+1}{3000+1}.
\end{equation}

Finally, within each model, the $p$ values from the permutation tests for all ROIs are adjusted using the Benjamini–Hochberg FDR. If an ROI satisfies both $\bar{d}_{r}^{(m)}>0$ and $p_{\mathrm{FDR},r}^{(m)}<0.05$, its group-level emotion-decoding performance is considered significantly above chance. All ROIs meeting this criterion are defined as significant emotion-discriminative ROIs and are included in the second stage of CLIP-to-fMRI encoding analysis.

\subsection{CLIP-NeuroPredict Framework}

To verify whether the significant ROIs identified during emotion decoding contain neural representations evoked by emotional-face stimuli, this study proposes the CLIP-NeuroPredict framework, which uses CLIP to extract visual semantic features and emotion-conditioned linear mappings to predict ROI voxel responses for each subject and emotion condition.

Specifically, for the $i$th stimulus image $I_i$, the CLIP image encoder $g_{\text{CLIP}}(\cdot)$ outputs a semantic feature vector
\begin{equation}
\mathbf{z}_i = g_{\text{CLIP}}(I_i) \in \mathbb{R}^{D},
\end{equation}
where $D$ is the embedding dimension. For each subject $s$ and emotion condition $e$, a separate set of readout parameters is learned. For the $V$ valid voxels within the target ROI, the voxel-semantic projection matrix is defined as $\mathbf{W}^{(s,e)} \in \mathbb{R}^{V \times D}$ and the bias vector $\mathbf{b}^{(s,e)} \in \mathbb{R}^{V}$. The predicted fMRI response is
\begin{equation}
\hat{\mathbf{y}}_i^{(s,e)} = \mathbf{W}^{(s,e)} \mathbf{z}_i + \mathbf{b}^{(s,e)} \in \mathbb{R}^{V}.
\end{equation}
The $v$th row \(\mathbf{w}_v^\top\) of \(\mathbf{W}^{(s,e)}\) represents the semantic tuning profile of the $v$th voxel.

Prior to feature extraction, this study perform emotion-aware image-text contrastive fine-tuning on CLIP. Given an image–text pair \((I_i, T_i)\), normalized embeddings \(\mathbf{z}_i\) and \(\mathbf{t}_i\) are obtained from the image and text encoders, respectively. The similarity matrix within a batch is
\begin{equation}
S_{ij} = \tau \mathbf{z}_i^\top \mathbf{t}_j,
\end{equation}
where \(\tau\) is the temperature parameter. A symmetric cross-entropy loss is used:
\begin{equation}
\mathcal{L}_{\text{CLIP}} = \frac{1}{2} \Bigl[ \text{CE}(S, \mathbf{y}) + \text{CE}(S^\top, \mathbf{y}) \Bigr],
\end{equation}
where \(\mathbf{y}\) contains the indices of the correct image-text pair within the batch. During fine-tuning, only the image encoder is updated, improving its sensitivity to emotion cues conveyed by faces while preserving cross-modal alignment.

\begin{figure}[!htbp]
    \centering
    \includegraphics[width=\columnwidth]{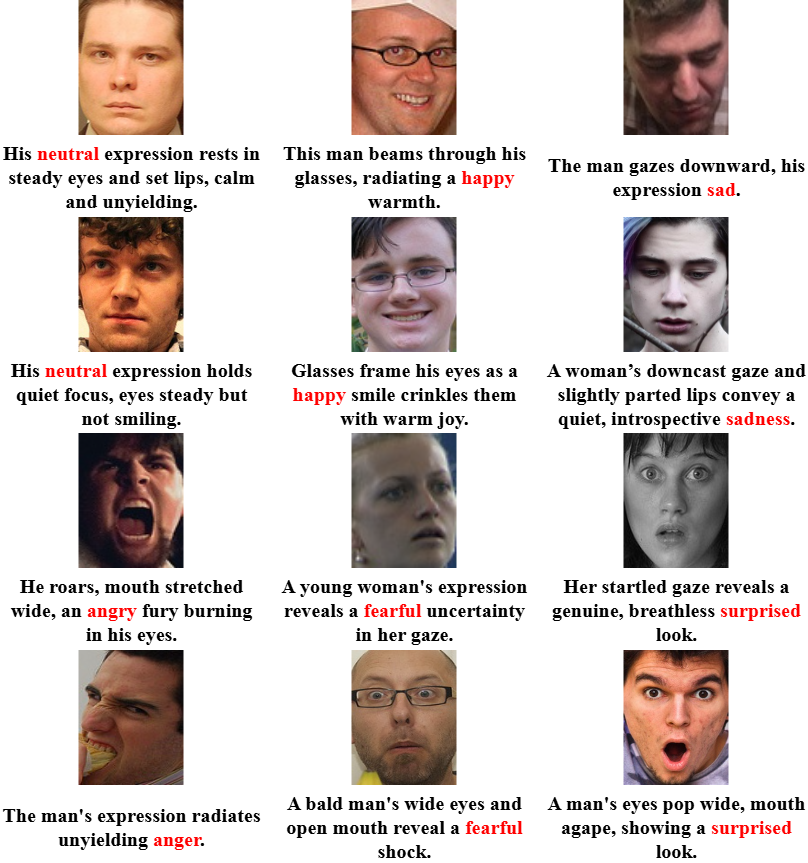}
\caption{Twelve image-text pairs for emotion-aware CLIP fine-tuning, with two examples per category. Emotion terms are highlighted in red.}
\label{fig:clip_pairs}
\end{figure}

Figure~\ref{fig:clip_pairs} presents two image-text pairs per emotion category, with descriptions specifying the expressed emotion and visible facial cues.

Subsequently, the fine-tuned CLIP encoder extracts trial level semantic features aligned with the corresponding fMRI responses. For subject \(s\) and emotion \(e\), let the training set contain \(N\) sample pairs; the feature matrix and and response matrices are given by
\begin{equation}
\mathbf{Z} = [\mathbf{z}_1, \dots, \mathbf{z}_N]^\top \in \mathbb{R}^{N \times D}, \quad
\mathbf{Y}^{(s,e)} \in \mathbb{R}^{N \times V}.
\end{equation}
To account for voxel-wise differences in response scale, the responses are first Z-score normalized based on the voxel-wise mean \(\boldsymbol{\mu} \in \mathbb{R}^V\) and standard deviation \(\boldsymbol{\sigma} \in \mathbb{R}^V\) of the training set:
\begin{equation}
\tilde{\mathbf{Y}}_{:,v}^{(s,e)} = \frac{\mathbf{Y}_{:,v}^{(s,e)} - \mu_v}{\sigma_v + \varepsilon},
\end{equation}
where \(\varepsilon\) is a small constant used to prevent division by zero. 

Because the CLIP features are high-dimensional relative to the number of trials, joint ridge regression is used to estimate the encoding mapping:
\begin{equation}
\mathcal{L}(\mathbf{W}, \mathbf{b}) = \frac{1}{2N} \left\| \tilde{\mathbf{Y}}^{(s,e)} - \mathbf{Z}\mathbf{W}^\top - \mathbf{1}\mathbf{b}^\top \right\|_F^2 + \frac{\alpha}{2} \|\mathbf{W}\ |_F^2,
\end{equation}
where \(\mathbf{1} \in \mathbb{R}^{N}\) is the vector of ones, \(\|\cdot\|_F\) is the Frobenius norm, and \(\alpha > 0\) is the regularization coefficient. This loss is equivalent to performing ridge regression independently for each voxel, with all voxels sharing the same regularization strength, which effectively reduces overfitting in high-dimensional settings.

The regularization coefficient $\alpha$ is automatically determined through cross-validation on the training set. The training pool is further divided into an internal training set $\mathcal{D}_{\mathrm{in}}$ and a validation set $\mathcal{D}_{\mathrm{val}}$. From the logarithmically spaced candidate set
\[
\mathcal{A}
=
\left\{
\alpha_j = 10^{t_j}
\right\},
\]
the value that minimizes the validation mean squared error is selected:
\begin{equation}
\alpha^{*}
=
\arg\min_{\alpha \in \mathcal{A}}
\frac{1}{|\mathcal{D}_{\mathrm{val}}|V}
\left\|
\tilde{\mathbf{Y}}_{\mathrm{val}}^{(s,e)}
-
\mathbf{Z}_{\mathrm{val}}
\mathbf{W}_{\alpha}^{\top}
-
\mathbf{1}
\mathbf{b}_{\alpha}^{\top}
\right\|_{F}^{2}.
\end{equation}

Finally, $\alpha^{*}$ is used to refit
$\left(\mathbf{W}^{*},\mathbf{b}^{*}\right)$
on the full training set and to predict voxel responses on an independent test set.

Encoding is evaluated using MAE, median voxel-wise Pearson correlation ($r$), and $R^2_{\mathrm{ROI}}=\operatorname{median}_{v}(r_v^2)$. MAE is computed from standardized responses. Metrics are averaged across 10 random-seed runs per participant and reported as mean $\pm$ standard deviation across eight participants.

Overall, CLIP-NeuroPredict quantifies the mapping from semantic features of emotional-face stimuli to ROI voxel responses. Held-out response prediction assesses the correspondence between CLIP features and responses in decoding-significant ROIs.

\begin{figure*}[!t]
    \centering
    \includegraphics[width=0.9\linewidth]{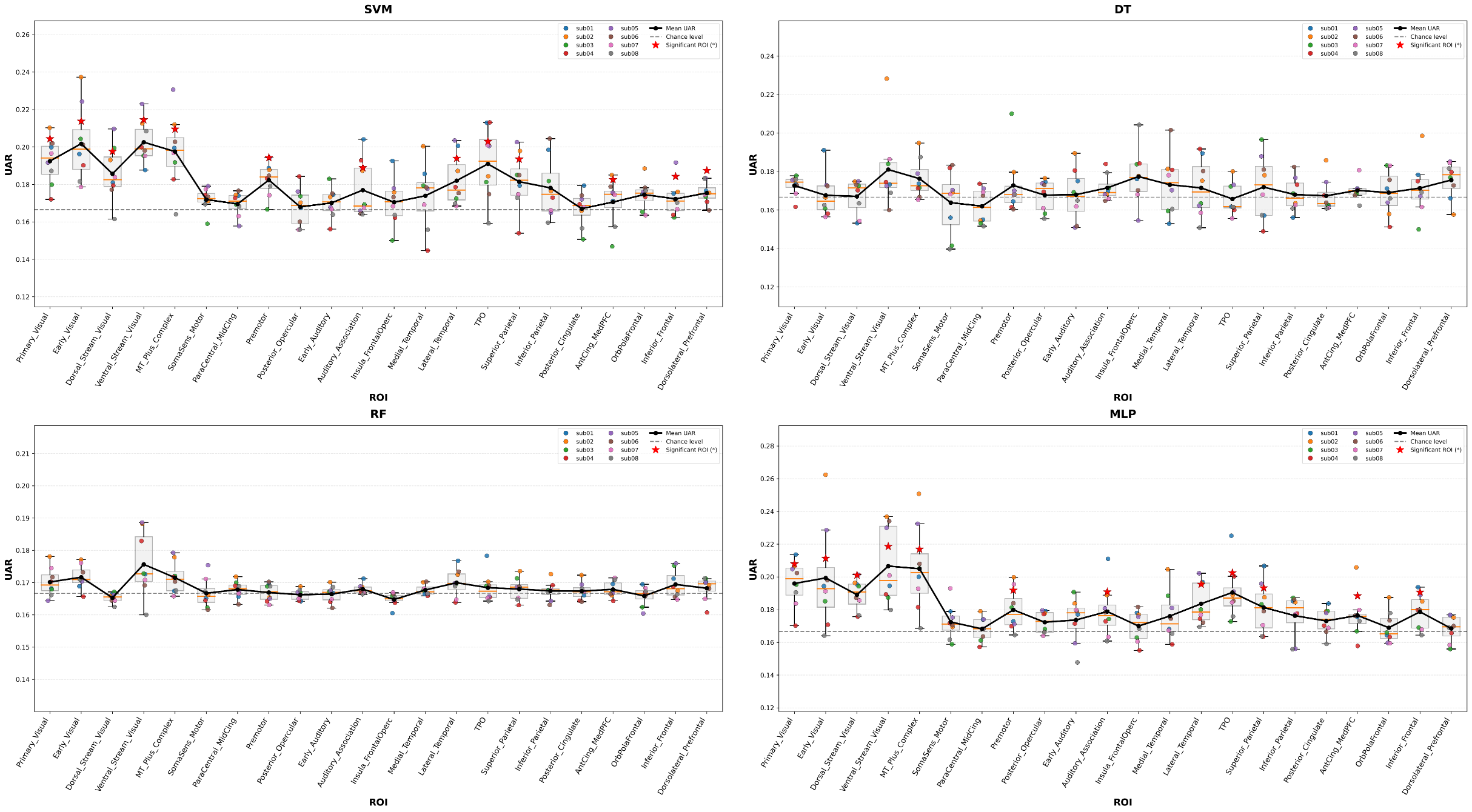}
\caption{Emotion decoding performance, measured by UAR, of four machine learning classifiers across different ROIs. Colored dots represent each participant’s decoding performance, and box plots summarize the distribution across participants within each ROI. The gray dashed line indicates the theoretical chance level, and red asterisks denote ROIs with decoding performance significantly above chance following FDR correction (FDR-adjusted $p < 0.05$).}
\label{fig:3}
\end{figure*}

\section{Experiments}

This section first evaluates ROI-level emotion decoding on NSD facial-emotion trials using permutation testing and FDR correction, then constructs CLIP-based voxel-level encoding models for significant ROIs and compares predicted and observed fMRI activation patterns, and finally compares ViT-32 (CLIP) and ResNet50 (CLIP) across visual backbones.

\subsection{Machine Learning Decoding Results}

\begin{figure*}[!t]
    \centering
    \includegraphics[width=0.9\linewidth]{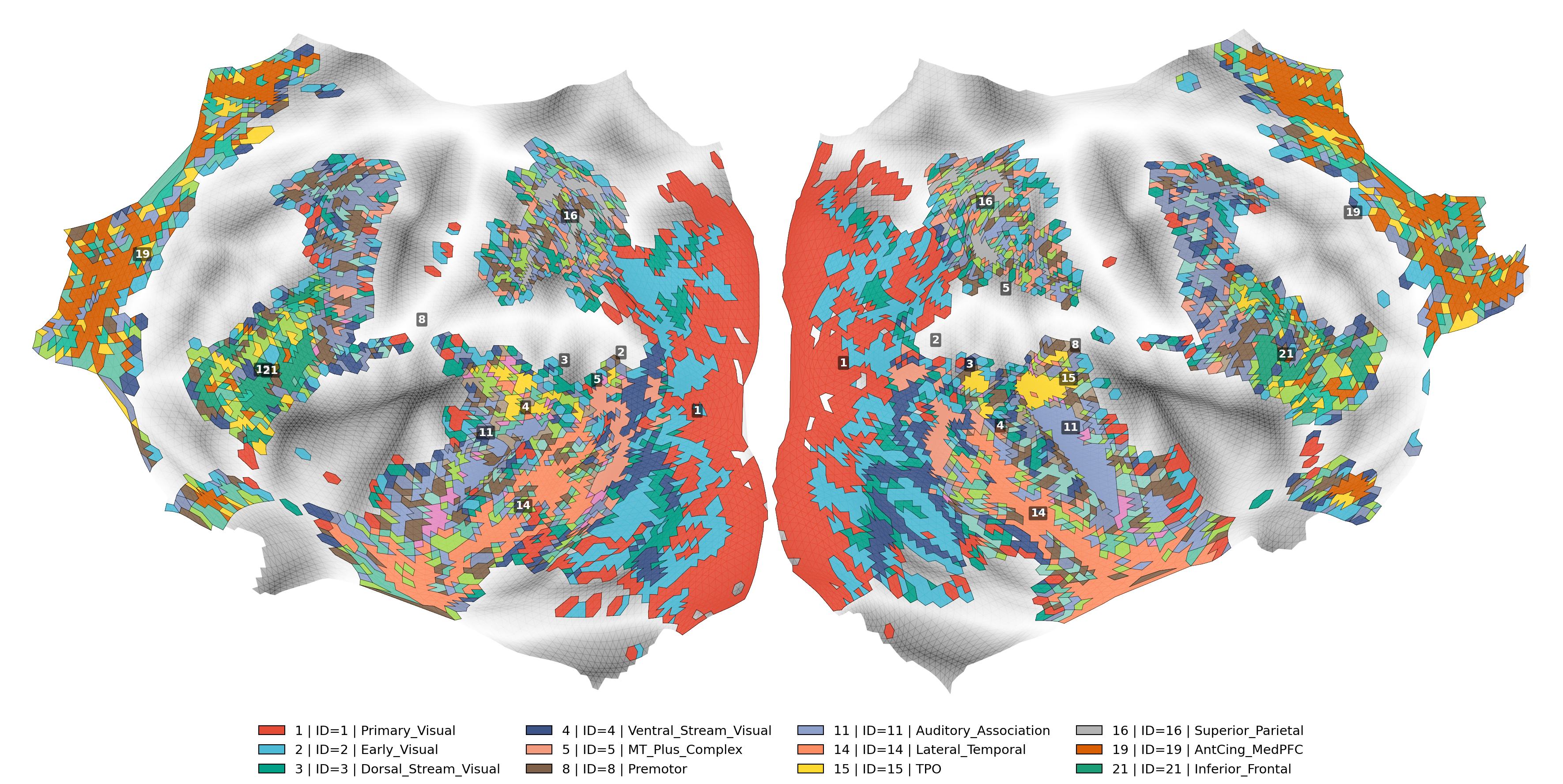}
\caption{Distribution of 12 significant ROIs across the cerebral cortex.
}
\label{fig:4}
\end{figure*}

As shown in Fig.~\ref{fig:3}, the analysis first evaluates whether facial-emotion information can be decoded from cortical activity patterns in the NSD Facial Emotion Task. After permutation testing and FDR correction, both the SVM and MLP identify multiple ROIs with decoding performance significantly above the chance level. Specifically, the SVM identifies 13 significant ROIs, while the MLP identifies 12 significant ROIs. Notably, all 12 ROIs identified by the MLP are included in the set of significant ROIs detected by the SVM, indicating a high degree of consistency and stability between the emotion-decoding results of the two models. The cortical distribution of these 12 consistently identified ROIs is further illustrated in Fig.~\ref{fig:4}.

Among these regions, visual systems exhibit the strongest decoding performance. For the MLP, the ventral visual pathway achieves the highest UAR, followed by the MT Plus complex, early visual areas, and primary visual areas. The SVM exhibits a similar pattern, with the ventral visual pathway and early visual areas achieving the highest decoding scores. These results suggest that facial emotional information is strongly represented within the visual cortical hierarchy, while higher-order temporal, parietal, and frontal regions may also be involved in emotion discrimination.

Table~\ref{tab:decoding_detailed} gives ROI-averaged UARs of 0.181 (MLP), 0.180 (SVM), 0.171 (DT), and 0.168 (RF). SVM slightly exceeds MLP in mean F1 (0.178 vs.\ 0.177), reversing their UAR ranking. RF has the highest ACC and lowest F1 in every ROI. The five visual ROIs have higher mean UARs than the other 17 (MLP: 0.199 vs.\ 0.176; SVM: 0.196 vs.\ 0.175), where TPO leads (0.190 and 0.191).

\begin{table*}[!tp]
\centering
\caption{Decoding performance across 22 ROIs (mean $\pm$ SD across eight participants, after averaging 10 random-seed runs). ACC: accuracy; F1: macro-F1; UAR: unweighted average recall; UF1: unweighted F1. F1 and UF1 values coincide.}
\label{tab:decoding_detailed}
\setlength{\tabcolsep}{2.2pt}
\renewcommand{\arraystretch}{1.05}
\footnotesize
\resizebox{\textwidth}{!}{%
\begin{tabular}{c l *{8}{c}}
\toprule
\multicolumn{10}{c}{\textbf{(a) SVM and DT}} \\
\midrule
\multirow{2}{*}{\textbf{ROI ID}}
& \multirow{2}{*}{\textbf{ROI}}
& \multicolumn{4}{c}{\textbf{SVM}}
& \multicolumn{4}{c}{\textbf{DT}} \\
\cmidrule(lr){3-6}
\cmidrule(lr){7-10}
& & \textbf{ACC} & \textbf{F1} & \textbf{UAR} & \textbf{UF1}
& \textbf{ACC} & \textbf{F1} & \textbf{UAR} & \textbf{UF1} \\
\midrule
1 & Primary\_Visual
& 0.359 $\pm$ 0.020 & 0.192 $\pm$ 0.013 & 0.192 $\pm$ 0.012 & 0.192 $\pm$ 0.013
& 0.313 $\pm$ 0.013 & 0.172 $\pm$ 0.005 & 0.173 $\pm$ 0.005 & 0.172 $\pm$ 0.005 \\
2 & Early\_Visual
& 0.374 $\pm$ 0.015 & 0.203 $\pm$ 0.022 & 0.202 $\pm$ 0.020 & 0.203 $\pm$ 0.022
& 0.311 $\pm$ 0.013 & 0.168 $\pm$ 0.011 & 0.168 $\pm$ 0.011 & 0.168 $\pm$ 0.011 \\
3 & Dorsal\_Stream\_Visual
& 0.358 $\pm$ 0.011 & 0.185 $\pm$ 0.016 & 0.186 $\pm$ 0.015 & 0.185 $\pm$ 0.016
& 0.311 $\pm$ 0.017 & 0.167 $\pm$ 0.009 & 0.167 $\pm$ 0.009 & 0.167 $\pm$ 0.009 \\
4 & Ventral\_Stream\_Visual
& 0.380 $\pm$ 0.016 & 0.202 $\pm$ 0.014 & 0.203 $\pm$ 0.011 & 0.202 $\pm$ 0.014
& 0.316 $\pm$ 0.020 & 0.181 $\pm$ 0.022 & 0.181 $\pm$ 0.021 & 0.181 $\pm$ 0.022 \\
5 & MT\_Plus\_Complex
& 0.368 $\pm$ 0.015 & 0.197 $\pm$ 0.022 & 0.198 $\pm$ 0.020 & 0.197 $\pm$ 0.022
& 0.313 $\pm$ 0.022 & 0.176 $\pm$ 0.011 & 0.176 $\pm$ 0.010 & 0.176 $\pm$ 0.011 \\
6 & SomaSens\_Motor
& 0.343 $\pm$ 0.021 & 0.170 $\pm$ 0.007 & 0.172 $\pm$ 0.006 & 0.170 $\pm$ 0.007
& 0.303 $\pm$ 0.025 & 0.163 $\pm$ 0.017 & 0.164 $\pm$ 0.017 & 0.163 $\pm$ 0.017 \\
7 & ParaCentral\_MidCing
& 0.339 $\pm$ 0.020 & 0.168 $\pm$ 0.007 & 0.170 $\pm$ 0.006 & 0.168 $\pm$ 0.007
& 0.306 $\pm$ 0.020 & 0.162 $\pm$ 0.009 & 0.162 $\pm$ 0.009 & 0.162 $\pm$ 0.009 \\
8 & Premotor
& 0.358 $\pm$ 0.019 & 0.180 $\pm$ 0.011 & 0.182 $\pm$ 0.009 & 0.180 $\pm$ 0.011
& 0.309 $\pm$ 0.009 & 0.173 $\pm$ 0.017 & 0.173 $\pm$ 0.016 & 0.173 $\pm$ 0.017 \\
9 & Posterior\_Opercular
& 0.333 $\pm$ 0.011 & 0.166 $\pm$ 0.013 & 0.168 $\pm$ 0.010 & 0.166 $\pm$ 0.013
& 0.308 $\pm$ 0.015 & 0.168 $\pm$ 0.009 & 0.168 $\pm$ 0.008 & 0.168 $\pm$ 0.009 \\
10 & Early\_Auditory
& 0.340 $\pm$ 0.015 & 0.167 $\pm$ 0.008 & 0.170 $\pm$ 0.008 & 0.167 $\pm$ 0.008
& 0.309 $\pm$ 0.017 & 0.167 $\pm$ 0.013 & 0.168 $\pm$ 0.014 & 0.167 $\pm$ 0.013 \\
11 & Auditory\_Association
& 0.351 $\pm$ 0.021 & 0.175 $\pm$ 0.018 & 0.177 $\pm$ 0.016 & 0.175 $\pm$ 0.018
& 0.311 $\pm$ 0.015 & 0.171 $\pm$ 0.007 & 0.171 $\pm$ 0.007 & 0.171 $\pm$ 0.007 \\
12 & Insula\_FrontalOperc
& 0.342 $\pm$ 0.020 & 0.167 $\pm$ 0.013 & 0.171 $\pm$ 0.013 & 0.167 $\pm$ 0.013
& 0.311 $\pm$ 0.024 & 0.178 $\pm$ 0.015 & 0.177 $\pm$ 0.014 & 0.178 $\pm$ 0.015 \\
13 & Medial\_Temporal
& 0.347 $\pm$ 0.018 & 0.171 $\pm$ 0.019 & 0.174 $\pm$ 0.017 & 0.171 $\pm$ 0.019
& 0.308 $\pm$ 0.022 & 0.173 $\pm$ 0.016 & 0.173 $\pm$ 0.016 & 0.173 $\pm$ 0.016 \\
14 & Lateral\_Temporal
& 0.359 $\pm$ 0.012 & 0.180 $\pm$ 0.015 & 0.182 $\pm$ 0.014 & 0.180 $\pm$ 0.015
& 0.316 $\pm$ 0.024 & 0.171 $\pm$ 0.015 & 0.171 $\pm$ 0.015 & 0.171 $\pm$ 0.015 \\
15 & TPO
& 0.356 $\pm$ 0.021 & 0.191 $\pm$ 0.022 & 0.191 $\pm$ 0.019 & 0.191 $\pm$ 0.022
& 0.304 $\pm$ 0.014 & 0.165 $\pm$ 0.008 & 0.166 $\pm$ 0.008 & 0.165 $\pm$ 0.008 \\
16 & Superior\_Parietal
& 0.344 $\pm$ 0.015 & 0.181 $\pm$ 0.017 & 0.181 $\pm$ 0.015 & 0.181 $\pm$ 0.017
& 0.310 $\pm$ 0.017 & 0.171 $\pm$ 0.016 & 0.172 $\pm$ 0.017 & 0.171 $\pm$ 0.016 \\
17 & Inferior\_Parietal
& 0.346 $\pm$ 0.024 & 0.177 $\pm$ 0.017 & 0.178 $\pm$ 0.016 & 0.177 $\pm$ 0.017
& 0.315 $\pm$ 0.013 & 0.168 $\pm$ 0.009 & 0.168 $\pm$ 0.009 & 0.168 $\pm$ 0.009 \\
18 & Posterior\_Cingulate
& 0.337 $\pm$ 0.014 & 0.164 $\pm$ 0.011 & 0.167 $\pm$ 0.009 & 0.164 $\pm$ 0.011
& 0.308 $\pm$ 0.017 & 0.167 $\pm$ 0.009 & 0.167 $\pm$ 0.009 & 0.167 $\pm$ 0.009 \\
19 & AntCing\_MedPFC
& 0.338 $\pm$ 0.024 & 0.169 $\pm$ 0.014 & 0.171 $\pm$ 0.012 & 0.169 $\pm$ 0.014
& 0.314 $\pm$ 0.014 & 0.170 $\pm$ 0.005 & 0.170 $\pm$ 0.005 & 0.170 $\pm$ 0.005 \\
20 & OrbPolaFrontal
& 0.346 $\pm$ 0.020 & 0.173 $\pm$ 0.008 & 0.175 $\pm$ 0.008 & 0.173 $\pm$ 0.008
& 0.311 $\pm$ 0.017 & 0.169 $\pm$ 0.011 & 0.169 $\pm$ 0.011 & 0.169 $\pm$ 0.011 \\
21 & Inferior\_Frontal
& 0.342 $\pm$ 0.015 & 0.170 $\pm$ 0.011 & 0.172 $\pm$ 0.009 & 0.170 $\pm$ 0.011
& 0.309 $\pm$ 0.022 & 0.170 $\pm$ 0.013 & 0.171 $\pm$ 0.014 & 0.170 $\pm$ 0.013 \\
22 & Dorsolateral\_Prefrontal
& 0.342 $\pm$ 0.015 & 0.174 $\pm$ 0.007 & 0.175 $\pm$ 0.006 & 0.174 $\pm$ 0.007
& 0.317 $\pm$ 0.013 & 0.175 $\pm$ 0.010 & 0.176 $\pm$ 0.010 & 0.175 $\pm$ 0.010 \\
\bottomrule
\end{tabular}
}
\par\medskip
\resizebox{\textwidth}{!}{%
\begin{tabular}{c l *{8}{c}}
\toprule
\multicolumn{10}{c}{\textbf{(b) RF and MLP}} \\
\midrule
\multirow{2}{*}{\textbf{ROI ID}}
& \multirow{2}{*}{\textbf{ROI}}
& \multicolumn{4}{c}{\textbf{RF}}
& \multicolumn{4}{c}{\textbf{MLP}} \\
\cmidrule(lr){3-6}
\cmidrule(lr){7-10}
& & \textbf{ACC} & \textbf{F1} & \textbf{UAR} & \textbf{UF1}
& \textbf{ACC} & \textbf{F1} & \textbf{UAR} & \textbf{UF1} \\
\midrule
1 & Primary\_Visual
& 0.437 $\pm$ 0.020 & 0.125 $\pm$ 0.007 & 0.170 $\pm$ 0.004 & 0.125 $\pm$ 0.007
& 0.389 $\pm$ 0.014 & 0.194 $\pm$ 0.017 & 0.196 $\pm$ 0.014 & 0.194 $\pm$ 0.017 \\
2 & Early\_Visual
& 0.439 $\pm$ 0.017 & 0.127 $\pm$ 0.007 & 0.172 $\pm$ 0.004 & 0.127 $\pm$ 0.007
& 0.392 $\pm$ 0.023 & 0.199 $\pm$ 0.043 & 0.199 $\pm$ 0.032 & 0.199 $\pm$ 0.043 \\
3 & Dorsal\_Stream\_Visual
& 0.429 $\pm$ 0.016 & 0.116 $\pm$ 0.004 & 0.165 $\pm$ 0.001 & 0.116 $\pm$ 0.004
& 0.379 $\pm$ 0.015 & 0.186 $\pm$ 0.011 & 0.189 $\pm$ 0.009 & 0.186 $\pm$ 0.011 \\
4 & Ventral\_Stream\_Visual
& 0.439 $\pm$ 0.015 & 0.135 $\pm$ 0.018 & 0.176 $\pm$ 0.010 & 0.135 $\pm$ 0.018
& 0.392 $\pm$ 0.022 & 0.207 $\pm$ 0.026 & 0.207 $\pm$ 0.023 & 0.207 $\pm$ 0.026 \\
5 & MT\_Plus\_Complex
& 0.437 $\pm$ 0.016 & 0.127 $\pm$ 0.010 & 0.172 $\pm$ 0.005 & 0.127 $\pm$ 0.010
& 0.393 $\pm$ 0.028 & 0.206 $\pm$ 0.029 & 0.205 $\pm$ 0.026 & 0.206 $\pm$ 0.029 \\
6 & SomaSens\_Motor
& 0.432 $\pm$ 0.020 & 0.118 $\pm$ 0.007 & 0.167 $\pm$ 0.005 & 0.118 $\pm$ 0.007
& 0.361 $\pm$ 0.024 & 0.167 $\pm$ 0.014 & 0.172 $\pm$ 0.011 & 0.167 $\pm$ 0.014 \\
7 & ParaCentral\_MidCing
& 0.434 $\pm$ 0.019 & 0.120 $\pm$ 0.004 & 0.168 $\pm$ 0.003 & 0.120 $\pm$ 0.004
& 0.353 $\pm$ 0.014 & 0.163 $\pm$ 0.010 & 0.168 $\pm$ 0.007 & 0.163 $\pm$ 0.010 \\
8 & Premotor
& 0.431 $\pm$ 0.016 & 0.120 $\pm$ 0.003 & 0.167 $\pm$ 0.003 & 0.120 $\pm$ 0.003
& 0.374 $\pm$ 0.023 & 0.175 $\pm$ 0.016 & 0.180 $\pm$ 0.013 & 0.175 $\pm$ 0.016 \\
9 & Posterior\_Opercular
& 0.432 $\pm$ 0.017 & 0.116 $\pm$ 0.004 & 0.166 $\pm$ 0.002 & 0.116 $\pm$ 0.004
& 0.363 $\pm$ 0.023 & 0.167 $\pm$ 0.010 & 0.172 $\pm$ 0.007 & 0.167 $\pm$ 0.010 \\
10 & Early\_Auditory
& 0.433 $\pm$ 0.017 & 0.115 $\pm$ 0.005 & 0.166 $\pm$ 0.003 & 0.115 $\pm$ 0.005
& 0.361 $\pm$ 0.027 & 0.169 $\pm$ 0.016 & 0.174 $\pm$ 0.014 & 0.169 $\pm$ 0.016 \\
11 & Auditory\_Association
& 0.437 $\pm$ 0.016 & 0.117 $\pm$ 0.004 & 0.168 $\pm$ 0.002 & 0.117 $\pm$ 0.004
& 0.372 $\pm$ 0.016 & 0.174 $\pm$ 0.020 & 0.179 $\pm$ 0.016 & 0.174 $\pm$ 0.020 \\
12 & Insula\_FrontalOperc
& 0.430 $\pm$ 0.020 & 0.114 $\pm$ 0.004 & 0.165 $\pm$ 0.002 & 0.114 $\pm$ 0.004
& 0.364 $\pm$ 0.015 & 0.162 $\pm$ 0.012 & 0.170 $\pm$ 0.010 & 0.162 $\pm$ 0.012 \\
13 & Medial\_Temporal
& 0.437 $\pm$ 0.018 & 0.116 $\pm$ 0.002 & 0.168 $\pm$ 0.002 & 0.116 $\pm$ 0.002
& 0.367 $\pm$ 0.023 & 0.170 $\pm$ 0.017 & 0.176 $\pm$ 0.015 & 0.170 $\pm$ 0.017 \\
14 & Lateral\_Temporal
& 0.438 $\pm$ 0.014 & 0.121 $\pm$ 0.008 & 0.170 $\pm$ 0.004 & 0.121 $\pm$ 0.008
& 0.376 $\pm$ 0.016 & 0.180 $\pm$ 0.017 & 0.184 $\pm$ 0.013 & 0.180 $\pm$ 0.017 \\
15 & TPO
& 0.434 $\pm$ 0.014 & 0.121 $\pm$ 0.008 & 0.168 $\pm$ 0.005 & 0.121 $\pm$ 0.008
& 0.382 $\pm$ 0.020 & 0.187 $\pm$ 0.020 & 0.190 $\pm$ 0.016 & 0.187 $\pm$ 0.020 \\
16 & Superior\_Parietal
& 0.433 $\pm$ 0.012 & 0.121 $\pm$ 0.005 & 0.168 $\pm$ 0.004 & 0.121 $\pm$ 0.005
& 0.372 $\pm$ 0.010 & 0.177 $\pm$ 0.019 & 0.181 $\pm$ 0.015 & 0.177 $\pm$ 0.019 \\
17 & Inferior\_Parietal
& 0.433 $\pm$ 0.021 & 0.119 $\pm$ 0.004 & 0.167 $\pm$ 0.003 & 0.119 $\pm$ 0.004
& 0.366 $\pm$ 0.026 & 0.172 $\pm$ 0.017 & 0.176 $\pm$ 0.013 & 0.172 $\pm$ 0.017 \\
18 & Posterior\_Cingulate
& 0.431 $\pm$ 0.013 & 0.121 $\pm$ 0.006 & 0.167 $\pm$ 0.003 & 0.121 $\pm$ 0.006
& 0.364 $\pm$ 0.015 & 0.167 $\pm$ 0.012 & 0.173 $\pm$ 0.008 & 0.167 $\pm$ 0.012 \\
19 & AntCing\_MedPFC
& 0.436 $\pm$ 0.017 & 0.118 $\pm$ 0.006 & 0.168 $\pm$ 0.003 & 0.118 $\pm$ 0.006
& 0.365 $\pm$ 0.020 & 0.172 $\pm$ 0.017 & 0.176 $\pm$ 0.014 & 0.172 $\pm$ 0.017 \\
20 & OrbPolaFrontal
& 0.433 $\pm$ 0.021 & 0.114 $\pm$ 0.005 & 0.166 $\pm$ 0.003 & 0.114 $\pm$ 0.005
& 0.357 $\pm$ 0.026 & 0.164 $\pm$ 0.012 & 0.169 $\pm$ 0.010 & 0.164 $\pm$ 0.012 \\
21 & Inferior\_Frontal
& 0.437 $\pm$ 0.012 & 0.122 $\pm$ 0.006 & 0.169 $\pm$ 0.004 & 0.122 $\pm$ 0.006
& 0.370 $\pm$ 0.021 & 0.174 $\pm$ 0.015 & 0.179 $\pm$ 0.011 & 0.174 $\pm$ 0.015 \\
22 & Dorsolateral\_Prefrontal
& 0.434 $\pm$ 0.015 & 0.121 $\pm$ 0.007 & 0.168 $\pm$ 0.004 & 0.121 $\pm$ 0.007
& 0.358 $\pm$ 0.015 & 0.163 $\pm$ 0.010 & 0.168 $\pm$ 0.008 & 0.163 $\pm$ 0.010 \\
\bottomrule
\end{tabular}
}
\end{table*}

\begin{figure*}[!tp]
    \centering
    \includegraphics[width=0.94\textwidth]{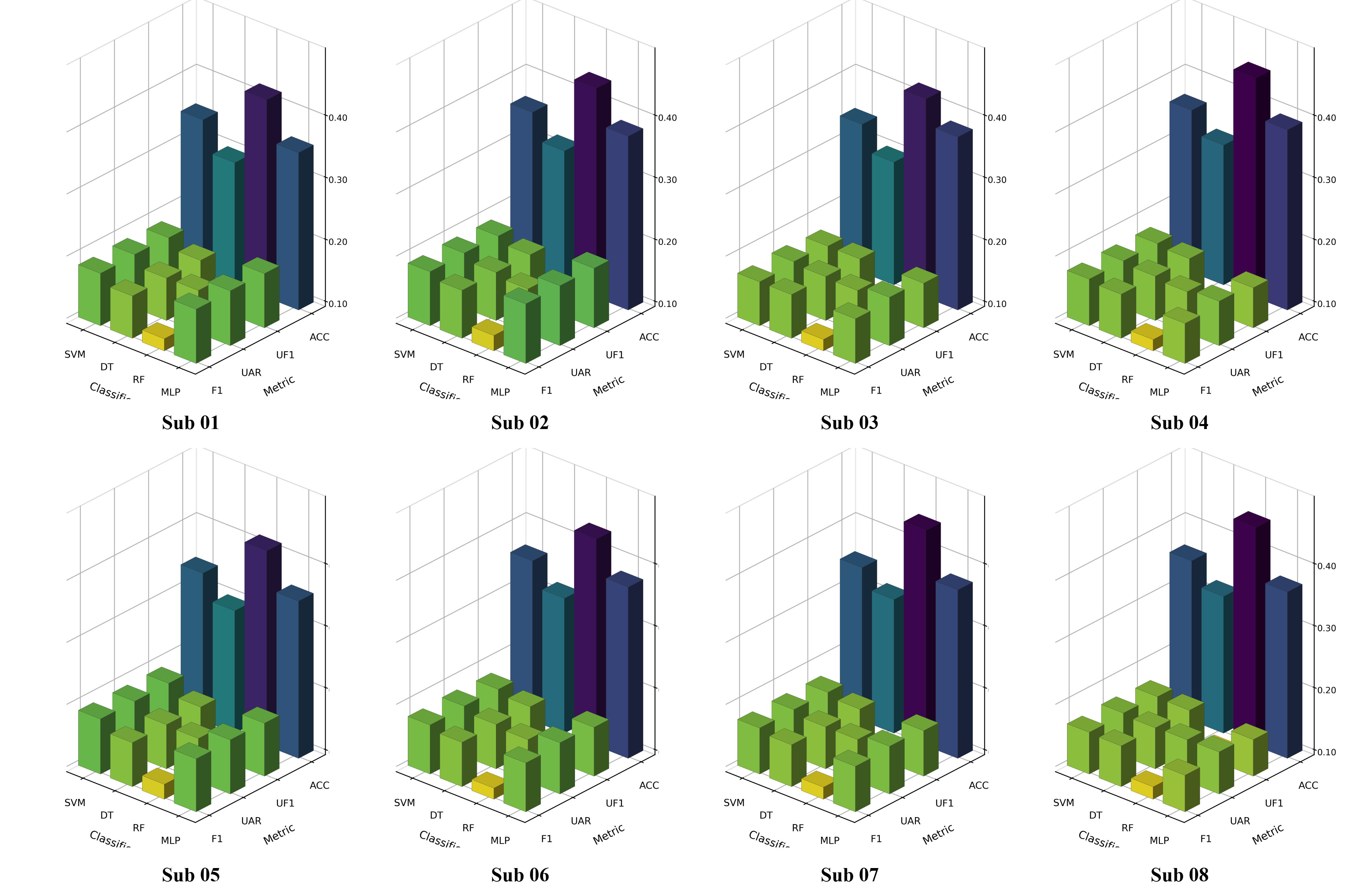}
\caption{Subject-level ACC, F1, UAR, and UF1 for four classifiers, averaged across 10 random-seed runs and 22 ROIs.}
\label{fig:subject_decoding}
\end{figure*}

Figure~\ref{fig:subject_decoding} shows a consistent classifier pattern across participants: RF achieves the highest ACC and the lowest F1 and UF1.

DT and RF identify no significant ROIs after FDR correction, suggesting that tree-based feature partitioning is less effective than the SVM and MLP in capturing the distributed high-dimensional response patterns in this dataset. Overall, the consistent and significant ROIs obtained using the SVM and MLP provide reliable decoding evidence, indicating that facial emotion categories can be reliably decoded from distributed cortical activity. Voxel-level encoding then evaluates response prediction within these emotion-discriminative ROIs.

\begin{table*}[!tp]
\centering
\caption{Encoding performance across 12 ROIs (mean $\pm$ SD across eight participants, after averaging 10 random-seed runs). MAE: mean absolute error; $r$: median voxel-wise Pearson correlation; $R^2$: median squared voxel-wise Pearson correlation.}
\label{tab:encoding_detailed}
\setlength{\tabcolsep}{2.0pt}
\renewcommand{\arraystretch}{1.05}
\footnotesize
\resizebox{\textwidth}{!}{%
\begin{tabular}{c *{9}{c}}
\toprule
\multicolumn{10}{c}{\textbf{(a) ViT-32 (CLIP)}} \\
\midrule
\multirow{2}{*}{\textbf{ROI ID}} & \multicolumn{3}{c}{\textbf{Positive}} & \multicolumn{3}{c}{\textbf{Negative}} & \multicolumn{3}{c}{\textbf{Neutral}} \\
\cmidrule(lr){2-4}\cmidrule(lr){5-7}\cmidrule(lr){8-10}
 & \textbf{MAE} & \textbf{$r$} & \textbf{$R^2$} & \textbf{MAE} & \textbf{$r$} & \textbf{$R^2$} & \textbf{MAE} & \textbf{$r$} & \textbf{$R^2$} \\
\midrule
19 & $0.7789 \pm 0.0149$ & $0.0059 \pm 0.0221$ & $0.0137 \pm 0.0034$ & $0.7855 \pm 0.0233$ & $0.0143 \pm 0.0170$ & $0.0080 \pm 0.0011$ & $0.7673 \pm 0.0303$ & $0.0204 \pm 0.0274$ & $0.0134 \pm 0.0019$ \\
11 & $0.7842 \pm 0.0203$ & $0.0063 \pm 0.0260$ & $0.0139 \pm 0.0035$ & $0.7873 \pm 0.0173$ & $0.0143 \pm 0.0110$ & $0.0079 \pm 0.0009$ & $0.7675 \pm 0.0297$ & $0.0146 \pm 0.0172$ & $0.0125 \pm 0.0017$ \\
3 & $0.7815 \pm 0.0208$ & $0.0450 \pm 0.0286$ & $0.0150 \pm 0.0024$ & $0.7940 \pm 0.0299$ & $0.0550 \pm 0.0320$ & $0.0109 \pm 0.0032$ & $0.7740 \pm 0.0323$ & $0.0625 \pm 0.0341$ & $0.0157 \pm 0.0042$ \\
2 & $0.7798 \pm 0.0148$ & $0.0560 \pm 0.0150$ & $0.0171 \pm 0.0042$ & $0.7926 \pm 0.0292$ & $0.0566 \pm 0.0208$ & $0.0107 \pm 0.0021$ & $0.7658 \pm 0.0281$ & $0.0665 \pm 0.0202$ & $0.0162 \pm 0.0030$ \\
21 & $0.7787 \pm 0.0206$ & $0.0108 \pm 0.0226$ & $0.0136 \pm 0.0033$ & $0.7813 \pm 0.0172$ & $0.0175 \pm 0.0165$ & $0.0081 \pm 0.0013$ & $0.7638 \pm 0.0230$ & $0.0314 \pm 0.0272$ & $0.0137 \pm 0.0020$ \\
14 & $0.7717 \pm 0.0195$ & $0.0136 \pm 0.0104$ & $0.0140 \pm 0.0035$ & $0.7808 \pm 0.0219$ & $0.0142 \pm 0.0100$ & $0.0081 \pm 0.0010$ & $0.7560 \pm 0.0311$ & $0.0147 \pm 0.0133$ & $0.0131 \pm 0.0018$ \\
5 & $0.7850 \pm 0.0285$ & $0.0755 \pm 0.0272$ & $0.0179 \pm 0.0019$ & $0.7963 \pm 0.0224$ & $0.0770 \pm 0.0349$ & $0.0131 \pm 0.0034$ & $0.7734 \pm 0.0283$ & $0.0895 \pm 0.0430$ & $0.0195 \pm 0.0030$ \\
8 & $0.7880 \pm 0.0106$ & $0.0220 \pm 0.0289$ & $0.0141 \pm 0.0036$ & $0.7961 \pm 0.0186$ & $0.0256 \pm 0.0166$ & $0.0086 \pm 0.0018$ & $0.7697 \pm 0.0242$ & $0.0371 \pm 0.0292$ & $0.0138 \pm 0.0019$ \\
1 & $0.7818 \pm 0.0239$ & $0.0475 \pm 0.0405$ & $0.0171 \pm 0.0054$ & $0.7982 \pm 0.0299$ & $0.0560 \pm 0.0268$ & $0.0103 \pm 0.0030$ & $0.7652 \pm 0.0312$ & $0.0530 \pm 0.0361$ & $0.0162 \pm 0.0049$ \\
16 & $0.7834 \pm 0.0352$ & $0.0208 \pm 0.0264$ & $0.0138 \pm 0.0040$ & $0.7976 \pm 0.0246$ & $0.0366 \pm 0.0253$ & $0.0088 \pm 0.0024$ & $0.7712 \pm 0.0346$ & $0.0391 \pm 0.0422$ & $0.0144 \pm 0.0029$ \\
15 & $0.8055 \pm 0.0356$ & $0.0415 \pm 0.0210$ & $0.0153 \pm 0.0035$ & $0.7943 \pm 0.0187$ & $0.0476 \pm 0.0264$ & $0.0100 \pm 0.0026$ & $0.7811 \pm 0.0240$ & $0.0441 \pm 0.0243$ & $0.0144 \pm 0.0021$ \\
4 & $0.7890 \pm 0.0285$ & $0.0677 \pm 0.0162$ & $0.0175 \pm 0.0029$ & $0.8012 \pm 0.0252$ & $0.0663 \pm 0.0273$ & $0.0117 \pm 0.0034$ & $0.7670 \pm 0.0261$ & $0.0694 \pm 0.0382$ & $0.0172 \pm 0.0056$ \\
\bottomrule
\end{tabular}
}
\par\medskip
\resizebox{\textwidth}{!}{%
\begin{tabular}{c *{9}{c}}
\toprule
\multicolumn{10}{c}{\textbf{(b) ResNet50 (CLIP)}} \\
\midrule
\multirow{2}{*}{\textbf{ROI ID}} & \multicolumn{3}{c}{\textbf{Positive}} & \multicolumn{3}{c}{\textbf{Negative}} & \multicolumn{3}{c}{\textbf{Neutral}} \\
\cmidrule(lr){2-4}\cmidrule(lr){5-7}\cmidrule(lr){8-10}
 & \textbf{MAE} & \textbf{$r$} & \textbf{$R^2$} & \textbf{MAE} & \textbf{$r$} & \textbf{$R^2$} & \textbf{MAE} & \textbf{$r$} & \textbf{$R^2$} \\
\midrule
19 & $0.7792 \pm 0.0154$ & $0.0075 \pm 0.0187$ & $0.0140 \pm 0.0036$ & $0.7859 \pm 0.0235$ & $0.0096 \pm 0.0220$ & $0.0081 \pm 0.0011$ & $0.7685 \pm 0.0316$ & $0.0116 \pm 0.0247$ & $0.0131 \pm 0.0021$ \\
11 & $0.7840 \pm 0.0203$ & $0.0013 \pm 0.0206$ & $0.0140 \pm 0.0037$ & $0.7875 \pm 0.0175$ & $0.0160 \pm 0.0106$ & $0.0079 \pm 0.0008$ & $0.7685 \pm 0.0309$ & $0.0114 \pm 0.0174$ & $0.0128 \pm 0.0018$ \\
3 & $0.7831 \pm 0.0215$ & $0.0347 \pm 0.0350$ & $0.0158 \pm 0.0032$ & $0.7934 \pm 0.0295$ & $0.0516 \pm 0.0268$ & $0.0106 \pm 0.0031$ & $0.7769 \pm 0.0360$ & $0.0511 \pm 0.0206$ & $0.0151 \pm 0.0022$ \\
2 & $0.7810 \pm 0.0156$ & $0.0528 \pm 0.0221$ & $0.0180 \pm 0.0053$ & $0.7929 \pm 0.0299$ & $0.0494 \pm 0.0237$ & $0.0106 \pm 0.0028$ & $0.7685 \pm 0.0300$ & $0.0558 \pm 0.0117$ & $0.0158 \pm 0.0020$ \\
21 & $0.7790 \pm 0.0209$ & $0.0115 \pm 0.0241$ & $0.0140 \pm 0.0032$ & $0.7808 \pm 0.0177$ & $0.0182 \pm 0.0116$ & $0.0081 \pm 0.0013$ & $0.7648 \pm 0.0242$ & $0.0244 \pm 0.0239$ & $0.0136 \pm 0.0021$ \\
14 & $0.7714 \pm 0.0194$ & $0.0120 \pm 0.0125$ & $0.0142 \pm 0.0036$ & $0.7811 \pm 0.0222$ & $0.0142 \pm 0.0092$ & $0.0080 \pm 0.0009$ & $0.7572 \pm 0.0326$ & $0.0119 \pm 0.0113$ & $0.0131 \pm 0.0019$ \\
5 & $0.7863 \pm 0.0283$ & $0.0688 \pm 0.0288$ & $0.0178 \pm 0.0023$ & $0.7964 \pm 0.0220$ & $0.0720 \pm 0.0300$ & $0.0124 \pm 0.0034$ & $0.7763 \pm 0.0324$ & $0.0859 \pm 0.0361$ & $0.0192 \pm 0.0029$ \\
8 & $0.7881 \pm 0.0109$ & $0.0140 \pm 0.0285$ & $0.0139 \pm 0.0039$ & $0.7959 \pm 0.0185$ & $0.0280 \pm 0.0215$ & $0.0086 \pm 0.0012$ & $0.7709 \pm 0.0257$ & $0.0260 \pm 0.0233$ & $0.0132 \pm 0.0019$ \\
1 & $0.7835 \pm 0.0246$ & $0.0427 \pm 0.0502$ & $0.0186 \pm 0.0058$ & $0.7986 \pm 0.0308$ & $0.0483 \pm 0.0167$ & $0.0096 \pm 0.0019$ & $0.7674 \pm 0.0331$ & $0.0370 \pm 0.0303$ & $0.0154 \pm 0.0029$ \\
16 & $0.7840 \pm 0.0355$ & $0.0143 \pm 0.0352$ & $0.0143 \pm 0.0040$ & $0.7975 \pm 0.0241$ & $0.0346 \pm 0.0229$ & $0.0087 \pm 0.0015$ & $0.7730 \pm 0.0357$ & $0.0268 \pm 0.0267$ & $0.0134 \pm 0.0020$ \\
15 & $0.8066 \pm 0.0358$ & $0.0302 \pm 0.0241$ & $0.0155 \pm 0.0036$ & $0.7944 \pm 0.0183$ & $0.0465 \pm 0.0238$ & $0.0096 \pm 0.0019$ & $0.7838 \pm 0.0282$ & $0.0387 \pm 0.0278$ & $0.0147 \pm 0.0025$ \\
4 & $0.7898 \pm 0.0285$ & $0.0627 \pm 0.0173$ & $0.0173 \pm 0.0036$ & $0.8015 \pm 0.0254$ & $0.0616 \pm 0.0228$ & $0.0111 \pm 0.0027$ & $0.7693 \pm 0.0300$ & $0.0634 \pm 0.0208$ & $0.0161 \pm 0.0022$ \\
\bottomrule
\end{tabular}
}
\par\smallskip
\parbox{\textwidth}{\footnotesize\textit{ROI key:} 19, AntCing\_MedPFC; 11, Auditory\_Association; 3, Dorsal\_Stream\_Visual; 2, Early\_Visual; 21, Inferior\_Frontal; 14, Lateral\_Temporal; 5, MT\_Plus\_Complex; 8, Premotor; 1, Primary\_Visual; 16, Superior\_Parietal; 15, TPO; 4, Ventral\_Stream\_Visual.}
\end{table*}

\begin{figure*}[!tp]
    \centering
    \includegraphics[width=0.775\textwidth]{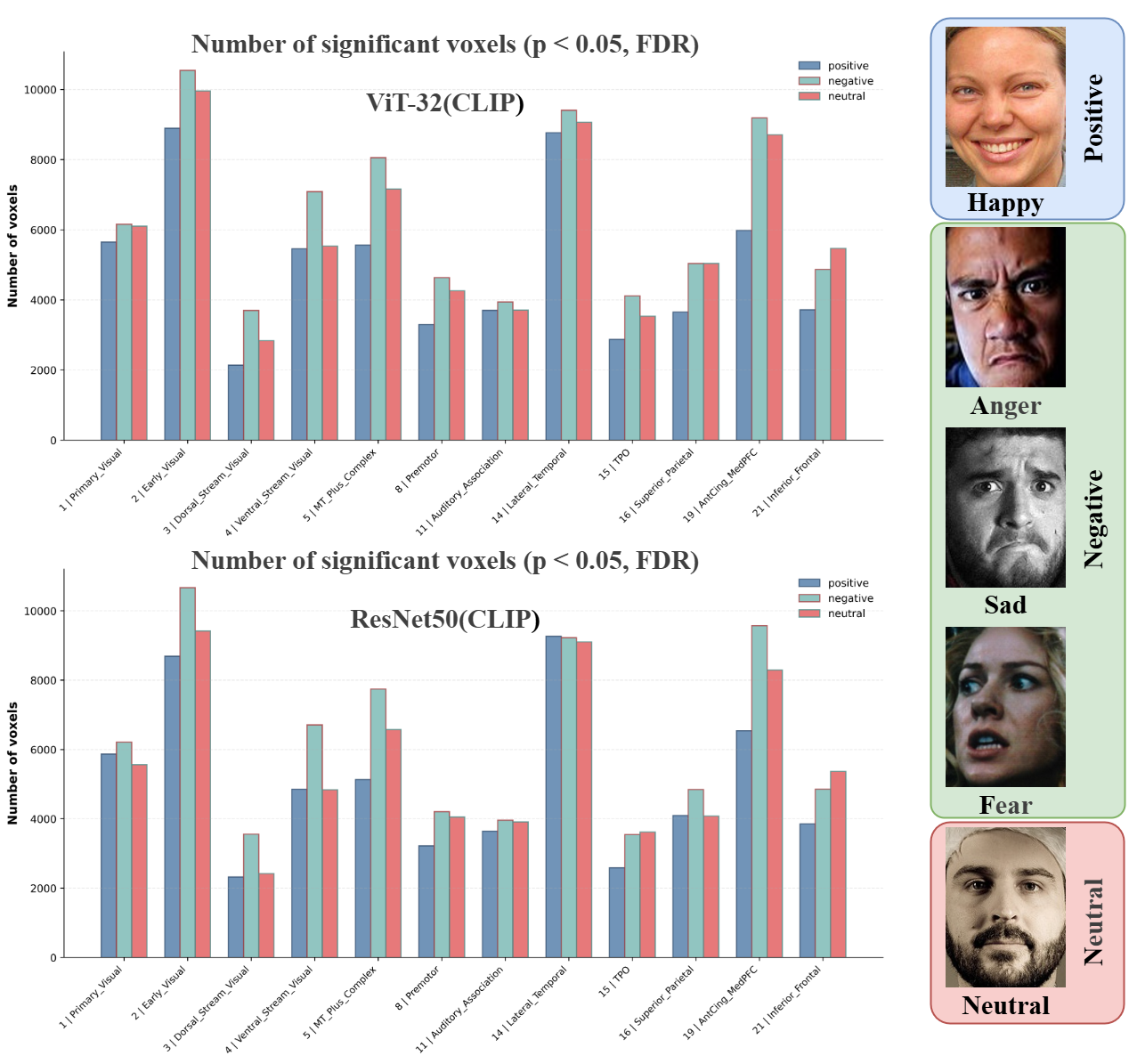}
\caption{Numbers of significant voxels across 12 emotion-related ROIs for ViT-32 (CLIP) and ResNet50 (CLIP). The upper and lower panels show results for ViT-32 (CLIP) and ResNet50 (CLIP), respectively. The bars show voxel counts under positive, negative, and neutral emotion conditions, with significance determined after FDR correction, $p < 0.05$.}
\label{fig:5}
\end{figure*}

\subsection{Significant Voxel Distribution across Emotion Conditions}

To further elucidate the voxel-level basis of the ROI-level decoding results, the number of voxels exhibiting significant predictive performance after FDR correction is quantified within the 12 significant ROIs identified in the first stage under positive, negative, and neutral emotion conditions. This analysis assesses whether these ROIs contain spatially distributed neural signals consistent with facial emotional representations.

As shown in Fig.~\ref{fig:5}, significant voxels are widely distributed across all 12 ROIs. Primary visual cortex, early visual cortex, dorsal and ventral visual pathways, and the MT Plus complex all contain a large number of significant voxels, indicating that emotion-category information is robustly expressed across multiple levels of the visual processing hierarchy. In addition, higher-order association cortices—such as the lateral temporal lobe, the temporo-parieto-occipital association area, and the medial prefrontal cortex—also exhibit significant effects, suggesting that facial emotional representation extend to systems related to semantic integration, emotional evaluation, motor preparation, and social cognition.

The number of significant voxels differs across different emotion conditions. the voxel counts in multiple ROIs were generally higher under negative and neutral conditions than under positive conditions, particularly in the early visual cortex, ventral visual pathway, MT Plus, lateral temporal lobe, and anterior cingulate cortex/medial prefrontal cortex regions. These differences may reflect variations among emotional categories in perceptual salience, facial expression ambiguity, and the strength of neural modulation.

\begin{figure*}[!tp]
    \centering
    \includegraphics[width=0.8\textwidth]{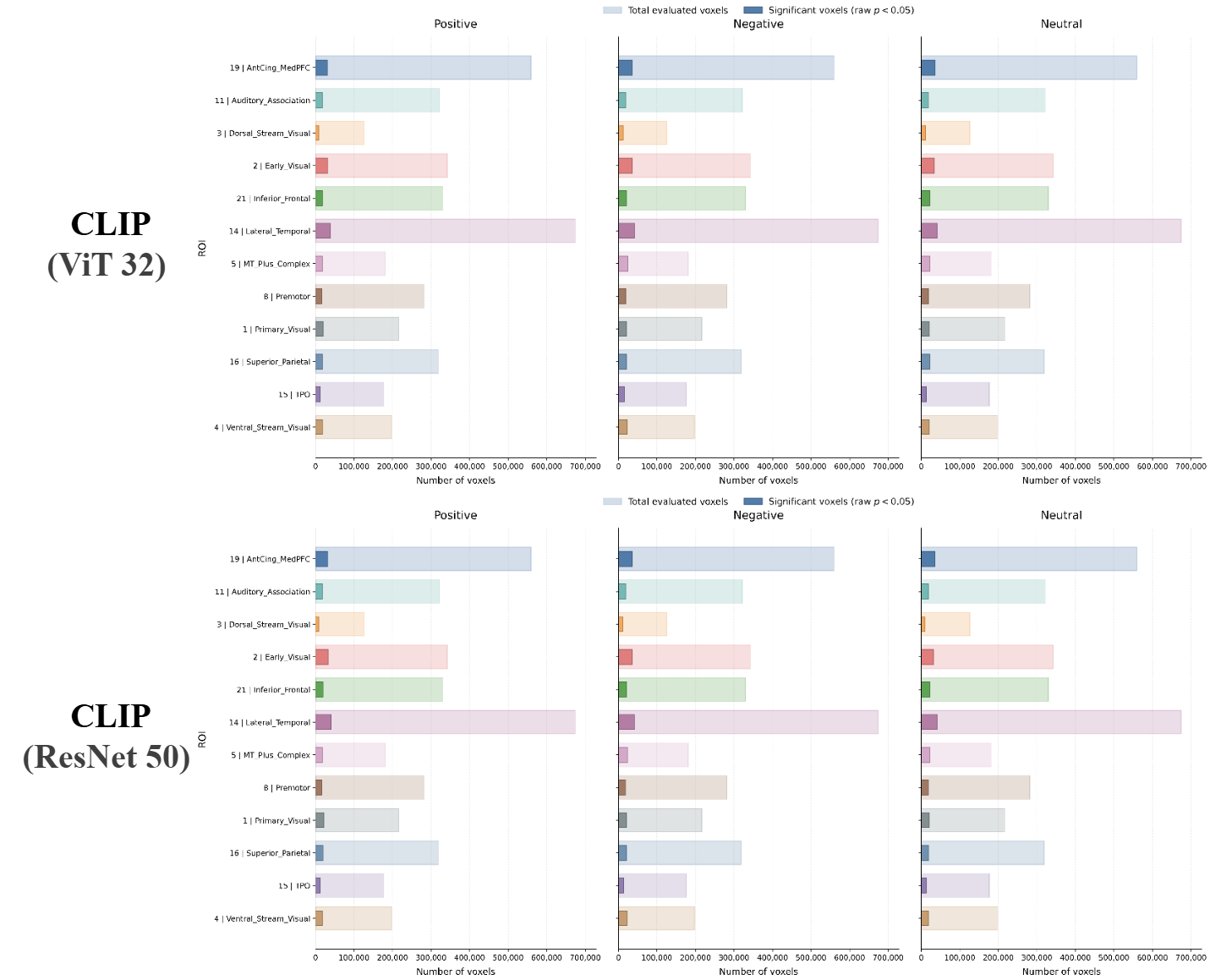}
\caption{Total (transparent) and significant (solid) voxel counts across 12 ROIs for ViT-32 (top) and ResNet50 (bottom). Columns show positive, negative, and neutral conditions. Counts are summed across eight participants after excluding near-zero-variance voxels; significance uses uncorrected $p<0.05$.}
\label{fig:total_significant_voxels}
\end{figure*}

Figure~\ref{fig:total_significant_voxels} shows the largest evaluated voxel pools in lateral temporal and anterior cingulate/medial prefrontal regions. Both backbones show similar regional profiles of significant voxel counts across emotion conditions.

\begin{figure*}[!t]
    \centering
    \includegraphics[width=0.8\linewidth]{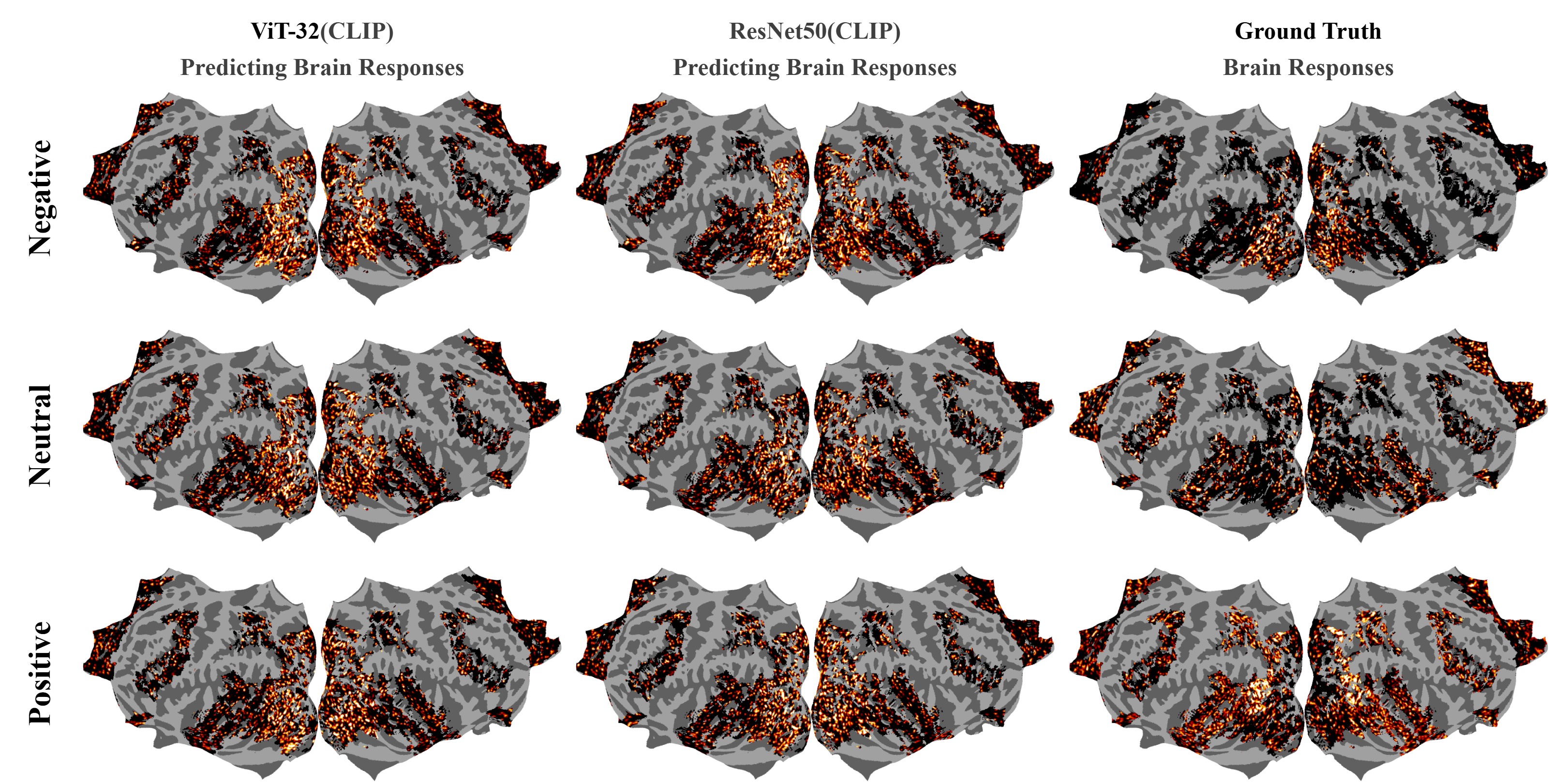}
\caption{Comparison of predicted and observed cortical activation patterns under positive, negative, and neutral conditions. Voxels are considered significant after FDR correction, $p < 0.05$.}
\label{fig:6}
\end{figure*}

\subsection{Comparison between ViT-32 (CLIP) and ResNet50 (CLIP)}

To determine whether the encoding results depend on a specific CLIP visual backbone, this study compares encoding models: ViT-32 (CLIP) and ResNet50 (CLIP). Both models use CLIP image embeddings as visual semantic features and map them to voxel-level fMRI responses via ridge regression.

As shown in Fig.~\ref{fig:5}, both models exhibit generally consistent prediction patterns across different ROIs and emotion conditions. Significant voxels are primarily distributed in the visual cortex and higher-order association areas, with particularly high concentrations in the early visual cortex, the ventral visual pathway, the MT Plus complex, the lateral temporal cortex, and the anterior cingulate cortex/medial prefrontal cortex.

ViT-32 (CLIP) retains more significant voxels in certain visual and association ROIs.

Table~\ref{tab:encoding_detailed} ranks MT Plus and the ventral stream first and second in $r$ across both backbones and all emotions. ViT-32 yields higher $r$ in 30 of 36 ROI--condition comparisons and lower MAE in 30 of 36 (overall mean differences: $+0.0053$ and $-0.0009$, respectively). MAE is lowest for neutral conditions and $R^2$ for negative conditions in every ROI for both backbones. Lateral temporal cortex yields the lowest neutral MAE (ViT-32: 0.7560; ResNet50: 0.7572). ROI-averaged $r$ is low (0.0294--0.0452).

\subsection{Comparison Between Predicted Neural Activation and Actual Neural Activation}

Finally, voxel-level cortical activation maps predicted by ViT-32 (CLIP) and ResNet50 (CLIP) under positive, neutral, and negative conditions are compared with the corresponding observed fMRI responses.

Figure~\ref{fig:6} shows corresponding activation patterns in posterior visual, temporal, and frontoparietal regions for both backbones. The predicted maps reproduce the broad anatomical distribution of observed responses.

\section{Conclusions}

This study combined ROI-level decoding with CLIP-based voxel-level encoding of emotional-face stimuli. SVM and MLP identified 12 common significant ROIs after FDR correction. Visual regions showed the highest UARs. ViT-32 and ResNet50 yielded similar encoding profiles across positive, negative, and neutral conditions, with low voxel-wise correlations and corresponding spatial activation patterns. These results link facial-emotion-discriminative cortical responses to predictable components of CLIP-derived visual representations.

Limitations of this study include the small number of participants, the limited number of emotional-face trials in the NSD dataset, and the relatively coarse spatial granularity of the HCPex 22-system atlas. Future work will evaluate this framework on a larger independent dataset, and incorporate finer functional parcellations and nonlinear encoding models. Such extensions may advance neuroscience-based affective computing and facilitate its application in real-world scenarios.


\twocolumn[]
\raggedbottom
\bibliographystyle{IEEEtran}
\IEEEtriggeratref{36}
\bibliography{ref}

\begin{thebibliography}{10}
\providecommand{\url}[1]{#1}
\csname url@samestyle\endcsname
\providecommand{\newblock}{\relax}
\providecommand{\bibinfo}[2]{#2}
\providecommand{\BIBentrySTDinterwordspacing}{\spaceskip=0pt\relax}
\providecommand{\BIBentryALTinterwordstretchfactor}{4}
\providecommand{\BIBentryALTinterwordspacing}{\spaceskip=\fontdimen2\font plus
\BIBentryALTinterwordstretchfactor\fontdimen3\font minus \fontdimen4\font\relax}
\providecommand{\BIBforeignlanguage}[2]{{%
\expandafter\ifx\csname l@#1\endcsname\relax
\typeout{** WARNING: IEEEtran.bst: No hyphenation pattern has been}%
\typeout{** loaded for the language `#1'. Using the pattern for}%
\typeout{** the default language instead.}%
\else
\language=\csname l@#1\endcsname
\fi
#2}}
\providecommand{\BIBdecl}{\relax}
\BIBdecl

\bibitem{lemau2021expressionvariability}
\BIBentryALTinterwordspacing
T.~L. Mau, K.~Hoemann, S.~H. Lyons, J.~M.~B. Fugate, E.~N. Brown, M.~Gendron, and L.~F. Barrett, ``Professional actors demonstrate variability, not stereotypical expressions, when portraying emotional states in photographs,'' \emph{Nature Communications}, vol.~12, no.~1, p. 5037, 2021. [Online]. Available: \url{https://www.nature.com/articles/s41467-021-25352-6}
\BIBentrySTDinterwordspacing

\bibitem{cowen2021sixteenexpressions}
\BIBentryALTinterwordspacing
A.~S. Cowen, D.~Keltner, F.~Schroff, B.~Jou, H.~Adam, and G.~Prasad, ``Sixteen facial expressions occur in similar contexts worldwide,'' \emph{Nature}, vol. 589, no. 7841, pp. 251--257, 2021. [Online]. Available: \url{https://www.nature.com/articles/s41586-020-3037-7}
\BIBentrySTDinterwordspacing

\bibitem{goel2024facecontext}
\BIBentryALTinterwordspacing
S.~Goel, J.~Jara-Ettinger, D.~C. Ong, and M.~Gendron, ``Face and context integration in emotion inference is limited and variable across categories and individuals,'' \emph{Nature Communications}, vol.~15, no.~1, p. 2443, 2024. [Online]. Available: \url{https://www.nature.com/articles/s41467-024-46670-5}
\BIBentrySTDinterwordspacing

\bibitem{kim2021contrastivefer}
\BIBentryALTinterwordspacing
D.~Kim and B.~C. Song, ``Contrastive adversarial learning for person independent facial emotion recognition,'' \emph{Proceedings of the AAAI Conference on Artificial Intelligence}, vol.~35, no.~7, pp. 5948--5956, 2021. [Online]. Available: \url{https://ojs.aaai.org/index.php/AAAI/article/view/16743}
\BIBentrySTDinterwordspacing

\bibitem{lee2023latentofer}
\BIBentryALTinterwordspacing
I.~Lee, E.~Lee, and S.~B. Yoo, ``Latent-ofer: Detect, mask, and reconstruct with latent vectors for occluded facial expression recognition,'' in \emph{Proceedings of the IEEE/CVF International Conference on Computer Vision}, vol. N/A, no. N/A, 2023, pp. 1536--1546. [Online]. Available: \url{https://openaccess.thecvf.com/content/ICCV2023/html/Lee_Latent-OFER_Detect_Mask_and_Reconstruct_with_Latent_Vectors_for_Occluded_Facial_ICCV_2023_paper.html}
\BIBentrySTDinterwordspacing

\bibitem{yang2024clef}
\BIBentryALTinterwordspacing
D.~Yang, K.~Yang, M.~Li, S.~Wang, S.~Wang, and L.~Zhang, ``Robust emotion recognition in context debiasing,'' in \emph{Proceedings of the IEEE/CVF Conference on Computer Vision and Pattern Recognition}, vol. N/A, no. N/A, 2024, pp. 12\,447--12\,457. [Online]. Available: \url{https://openaccess.thecvf.com/content/CVPR2024/html/Yang_Robust_Emotion_Recognition_in_Context_Debiasing_CVPR_2024_paper.html}
\BIBentrySTDinterwordspacing

\bibitem{zhao2021efficientface}
\BIBentryALTinterwordspacing
Z.~Zhao, Q.~Liu, and F.~Zhou, ``Robust lightweight facial expression recognition network with label distribution training,'' \emph{Proceedings of the AAAI Conference on Artificial Intelligence}, vol.~35, no.~4, pp. 3510--3519, 2021. [Online]. Available: \url{https://ojs.aaai.org/index.php/AAAI/article/view/16465}
\BIBentrySTDinterwordspacing

\bibitem{zou2022fewshotfer}
\BIBentryALTinterwordspacing
X.~Zou, Y.~Yan, J.-H. Xue, S.~Chen, and H.~Wang, ``When facial expression recognition meets few-shot learning: A joint and alternate learning framework,'' \emph{Proceedings of the AAAI Conference on Artificial Intelligence}, vol.~36, no.~5, pp. 5367--5375, 2022. [Online]. Available: \url{https://ojs.aaai.org/index.php/AAAI/article/view/20474}
\BIBentrySTDinterwordspacing

\bibitem{liu2022emotionalfacesv1}
\BIBentryALTinterwordspacing
T.~T. Liu, J.~Z. Fu, Y.~Chai, S.~Japee, G.~Chen, L.~G. Ungerleider, and E.~P. Merriam, ``Layer-specific, retinotopically-diffuse modulation in human visual cortex in response to viewing emotionally expressive faces,'' \emph{Nature Communications}, vol.~13, no.~1, p. 6302, 2022. [Online]. Available: \url{https://www.nature.com/articles/s41467-022-33580-7}
\BIBentrySTDinterwordspacing

\bibitem{higgins2021semanticdisentanglement}
\BIBentryALTinterwordspacing
I.~Higgins, L.~Chang, V.~Langston, D.~Hassabis, C.~Summerfield, D.~Tsao, and M.~Botvinick, ``Unsupervised deep learning identifies semantic disentanglement in single inferotemporal face patch neurons,'' \emph{Nature Communications}, vol.~12, no.~1, p. 6456, 2021. [Online]. Available: \url{https://www.nature.com/articles/s41467-021-26751-5}
\BIBentrySTDinterwordspacing

\bibitem{quianquiroga2023midfusiform}
\BIBentryALTinterwordspacing
R.~Q. Quiroga, M.~Boscaglia, J.~Jonas, H.~G. Rey, X.~Yan, L.~Maillard, S.~Colnat-Coulbois, L.~Koessler, and B.~Rossion, ``Single neuron responses underlying face recognition in the human midfusiform face-selective cortex,'' \emph{Nature Communications}, vol.~14, no.~1, p. 5661, 2023. [Online]. Available: \url{https://www.nature.com/articles/s41467-023-41323-5}
\BIBentrySTDinterwordspacing

\bibitem{yang2024braindecodes}
\BIBentryALTinterwordspacing
H.~Yang, J.~Gee, and J.~Shi, ``Brain decodes deep nets,'' in \emph{Proceedings of the IEEE/CVF Conference on Computer Vision and Pattern Recognition}, vol. N/A, no. N/A, 2024, pp. 23\,030--23\,040. [Online]. Available: \url{https://openaccess.thecvf.com/content/CVPR2024/html/Yang_Brain_Decodes_Deep_Nets_CVPR_2024_paper.html}
\BIBentrySTDinterwordspacing

\bibitem{takagi2023latentdiffusionbrain}
\BIBentryALTinterwordspacing
Y.~Takagi and S.~Nishimoto, ``High-resolution image reconstruction with latent diffusion models from human brain activity,'' in \emph{Proceedings of the IEEE/CVF Conference on Computer Vision and Pattern Recognition}, vol. N/A, no. N/A, 2023, pp. 14\,453--14\,463. [Online]. Available: \url{https://openaccess.thecvf.com/content/CVPR2023/html/Takagi_High-Resolution_Image_Reconstruction_With_Latent_Diffusion_Models_From_Human_Brain_Activity_CVPR_2023_paper.html}
\BIBentrySTDinterwordspacing

\bibitem{kragel2016decoding}
P.~A. Kragel and K.~S. LaBar, ``Decoding the nature of emotion in the brain,'' \emph{Trends in cognitive sciences}, vol.~20, no.~6, pp. 444--455, 2016.

\bibitem{saarimaki2016discrete}
H.~Saarim{\"a}ki, A.~Gotsopoulos, I.~P. J{\"a}{\"a}skel{\"a}inen, J.~Lampinen, P.~Vuilleumier, R.~Hari, M.~Sams, and L.~Nummenmaa, ``Discrete neural signatures of basic emotions,'' \emph{Cerebral cortex}, vol.~26, no.~6, pp. 2563--2573, 2016.

\bibitem{kneeland2025nsdimagery}
\BIBentryALTinterwordspacing
R.~Kneeland, P.~S. Scotti, G.~St-Yves, J.~Breedlove, K.~Kay, and T.~Naselaris, ``Nsd-imagery: A benchmark dataset for extending {fMRI} vision decoding methods to mental imagery,'' in \emph{Proceedings of the IEEE/CVF Conference on Computer Vision and Pattern Recognition}, vol. N/A, no. N/A, 2025, pp. 28\,852--28\,862. [Online]. Available: \url{https://openaccess.thecvf.com/content/CVPR2025/html/Kneeland_NSD-Imagery_A_Benchmark_Dataset_for_Extending_fMRI_Vision_Decoding_Methods_to_CVPR_2025_paper.html}
\BIBentrySTDinterwordspacing

\bibitem{wang2023clipbrain}
\BIBentryALTinterwordspacing
A.~Y. Wang, K.~Kay, T.~Naselaris, M.~J. Tarr, and L.~Wehbe, ``Better models of human high-level visual cortex emerge from natural language supervision with a large and diverse dataset,'' \emph{Nature Machine Intelligence}, vol.~5, no.~12, pp. 1415--1426, 2023. [Online]. Available: \url{https://www.nature.com/articles/s42256-023-00753-y}
\BIBentrySTDinterwordspacing

\bibitem{conwell2024inductivebiases}
\BIBentryALTinterwordspacing
C.~Conwell, J.~S. Prince, K.~N. Kay, G.~A. Alvarez, and T.~Konkle, ``A large-scale examination of inductive biases shaping high-level visual representation in brains and machines,'' \emph{Nature Communications}, vol.~15, no.~1, p. 9383, 2024. [Online]. Available: \url{https://www.nature.com/articles/s41467-024-53147-y}
\BIBentrySTDinterwordspacing

\bibitem{doerig2025llmbrain}
\BIBentryALTinterwordspacing
A.~Doerig, T.~C. Kietzmann, E.~Allen, Y.~Wu, T.~Naselaris, K.~Kay, and I.~Charest, ``High-level visual representations in the human brain are aligned with large language models,'' \emph{Nature Machine Intelligence}, vol.~7, no.~8, pp. 1220--1234, 2025. [Online]. Available: \url{https://www.nature.com/articles/s42256-025-01072-0}
\BIBentrySTDinterwordspacing

\bibitem{kay2008identifying}
K.~N. Kay, T.~Naselaris, R.~J. Prenger, and J.~L. Gallant, ``Identifying natural images from human brain activity,'' \emph{Nature}, vol. 452, no. 7185, pp. 352--355, 2008.

\bibitem{NeuroImage2011Naselaris}
T.~Naselaris, K.~N. Kay, S.~Nishimoto, and J.~L. Gallant, ``Encoding and decoding in fmri,'' \emph{NeuroImage}, vol.~56, no.~2, pp. 400--410, 2011, multivariate Decoding and Brain Reading.

\bibitem{yamins2014performance}
D.~L. Yamins, H.~Hong, C.~F. Cadieu, E.~A. Solomon, D.~Seibert, and J.~J. DiCarlo, ``Performance-optimized hierarchical models predict neural responses in higher visual cortex,'' \emph{Proceedings of the national academy of sciences}, vol. 111, no.~23, pp. 8619--8624, 2014.

\bibitem{icml2021Radford}
A.~Radford, J.~W. Kim, C.~Hallacy, A.~Ramesh, G.~Goh, S.~Agarwal, G.~Sastry, A.~Askell, P.~Mishkin, J.~Clark, G.~Krueger, and I.~Sutskever, ``Learning transferable visual models from natural language supervision,'' in \emph{Proceedings of the 38th International Conference on Machine Learning}, ser. Proceedings of Machine Learning Research, M.~Meila and T.~Zhang, Eds., vol. 139.\hskip 1em plus 0.5em minus 0.4em\relax PMLR, 18--24 Jul 2021, pp. 8748--8763.

\bibitem{li2022blip}
\BIBentryALTinterwordspacing
J.~Li, D.~Li, C.~Xiong, and S.~C.~H. Hoi, ``Blip: Bootstrapping language-image pre-training for unified vision-language understanding and generation,'' in \emph{Proceedings of the 39th International Conference on Machine Learning}, vol. 162, no. N/A, 2022, pp. 12\,888--12\,900. [Online]. Available: \url{https://proceedings.mlr.press/v162/li22n.html}
\BIBentrySTDinterwordspacing

\bibitem{wang2023better}
A.~Y. Wang, K.~Kay, T.~Naselaris, M.~J. Tarr, and L.~Wehbe, ``Better models of human high-level visual cortex emerge from natural language supervision with a large and diverse dataset,'' \emph{Nature Machine Intelligence}, vol.~5, no.~12, pp. 1415--1426, 2023.

\bibitem{conwell2024large}
C.~Conwell, J.~S. Prince, K.~N. Kay, G.~A. Alvarez, and T.~Konkle, ``A large-scale examination of inductive biases shaping high-level visual representation in brains and machines,'' \emph{Nature communications}, vol.~15, no.~1, p. 9383, 2024.

\bibitem{fang2022cliprobustness}
\BIBentryALTinterwordspacing
A.~Fang, G.~Ilharco, M.~Wortsman, Y.~Wan, V.~Shankar, A.~Dave, and L.~Schmidt, ``Data determines distributional robustness in contrastive language image pre-training ({CLIP}),'' in \emph{Proceedings of the 39th International Conference on Machine Learning}, vol. 162, no. N/A, 2022, pp. 6216--6234. [Online]. Available: \url{https://proceedings.mlr.press/v162/fang22a.html}
\BIBentrySTDinterwordspacing

\bibitem{scotti2023mindeye}
\BIBentryALTinterwordspacing
P.~S. Scotti, A.~Banerjee, J.~Goode, S.~Shabalin, A.~Nguyen, E.~Cohen, A.~J. Dempster, N.~Verlinde, E.~Yundler, D.~Weisberg, K.~A. Norman, and T.~M. Abraham, ``Reconstructing the mind's eye: {fMRI}-to-image with contrastive learning and diffusion priors,'' \emph{Advances in Neural Information Processing Systems}, vol.~36, no. N/A, pp. 24\,705--24\,728, 2023. [Online]. Available: \url{https://proceedings.neurips.cc/paper_files/paper/2023/hash/4ddab70bf41ffe5d423840644d3357f4-Abstract-Conference.html}
\BIBentrySTDinterwordspacing

\bibitem{scotti2024mindeye2}
\BIBentryALTinterwordspacing
P.~S. Scotti, M.~Tripathy, C.~Torrico, R.~Kneeland, T.~Chen, A.~Narang, C.~Santhirasegaran, J.~Xu, T.~Naselaris, K.~A. Norman, and T.~M. Abraham, ``{MindEye2}: Shared-subject models enable {fMRI}-to-image with 1 hour of data,'' \emph{Proceedings of Machine Learning Research}, vol. 235, no. N/A, pp. 44\,038--44\,059, 2024. [Online]. Available: \url{https://proceedings.mlr.press/v235/scotti24a.html}
\BIBentrySTDinterwordspacing

\bibitem{allen2022nsd}
\BIBentryALTinterwordspacing
E.~J. Allen, G.~St-Yves, Y.~Wu, J.~L. Breedlove, J.~S. Prince, L.~T. Dowdle, M.~Nau, B.~Caron, F.~Pestilli, I.~Charest, J.~B. Hutchinson, T.~Naselaris, and K.~Kay, ``A massive 7t {fMRI} dataset to bridge cognitive neuroscience and artificial intelligence,'' \emph{Nature Neuroscience}, vol.~25, no.~1, pp. 116--126, 2022. [Online]. Available: \url{https://www.nature.com/articles/s41593-021-00962-x}
\BIBentrySTDinterwordspacing

\bibitem{nguyen2023micronbert}
\BIBentryALTinterwordspacing
X.-B. Nguyen, C.~N. Duong, X.~Li, S.~Gauch, H.-S. Seo, and K.~Luu, ``Micron-bert: Bert-based facial micro-expression recognition,'' in \emph{Proceedings of the IEEE/CVF Conference on Computer Vision and Pattern Recognition}, vol. N/A, no. N/A, 2023, pp. 1482--1492. [Online]. Available: \url{https://openaccess.thecvf.com/content/CVPR2023/html/Nguyen_Micron-BERT_BERT-Based_Facial_Micro-Expression_Recognition_CVPR_2023_paper.html}
\BIBentrySTDinterwordspacing

\bibitem{li2023intensityaware}
\BIBentryALTinterwordspacing
H.~Li, H.~Niu, Z.~Zhu, and F.~Zhao, ``Intensity-aware loss for dynamic facial expression recognition in the wild,'' \emph{Proceedings of the AAAI Conference on Artificial Intelligence}, vol.~37, no.~1, pp. 67--75, 2023. [Online]. Available: \url{https://ojs.aaai.org/index.php/AAAI/article/view/25077}
\BIBentrySTDinterwordspacing

\bibitem{zhang2024opensetfer}
\BIBentryALTinterwordspacing
Y.~Zhang, Y.~Yao, X.~Liu, L.~Qin, W.~Wang, and W.~Deng, ``Open-set facial expression recognition,'' \emph{Proceedings of the AAAI Conference on Artificial Intelligence}, vol.~38, no.~1, pp. 646--654, 2024. [Online]. Available: \url{https://ojs.aaai.org/index.php/AAAI/article/view/27821}
\BIBentrySTDinterwordspacing

\bibitem{CVPR2023wang_DFER}
H.~Wang, B.~Li, S.~Wu, S.~Shen, F.~Liu, S.~Ding, and A.~Zhou, ``Rethinking the learning paradigm for dynamic facial expression recognition,'' in \emph{2023 IEEE/CVF Conference on Computer Vision and Pattern Recognition (CVPR)}, 2023, pp. 17\,958--17\,968.

\bibitem{wu2026facialr1}
\BIBentryALTinterwordspacing
J.~Wu, Y.~Shen, L.~Yan, H.~Sun, D.~Xia, J.~Huang, and M.~Cao, ``Facial-r1: Aligning reasoning and recognition for facial emotion analysis,'' \emph{Proceedings of the AAAI Conference on Artificial Intelligence}, vol.~40, no.~32, pp. 26\,939--26\,947, 2026. [Online]. Available: \url{https://ojs.aaai.org/index.php/AAAI/article/view/39906}
\BIBentrySTDinterwordspacing

\bibitem{zheng2023gaave}
\BIBentryALTinterwordspacing
J.~Zheng, B.~Li, S.~Zhang, S.~Wu, L.~Cao, and S.~Ding, ``Attack can benefit: An adversarial approach to recognizing facial expressions under noisy annotations,'' \emph{Proceedings of the AAAI Conference on Artificial Intelligence}, vol.~37, no.~3, pp. 3660--3668, 2023. [Online]. Available: \url{https://ojs.aaai.org/index.php/AAAI/article/view/25477}
\BIBentrySTDinterwordspacing

\bibitem{she2021dmue}
\BIBentryALTinterwordspacing
J.~She, Y.~Hu, H.~Shi, J.~Wang, Q.~Shen, and T.~Mei, ``Dive into ambiguity: Latent distribution mining and pairwise uncertainty estimation for facial expression recognition,'' \emph{Proceedings of the IEEE/CVF Conference on Computer Vision and Pattern Recognition}, vol. N/A, no. N/A, pp. 6248--6257, 2021. [Online]. Available: \url{https://openaccess.thecvf.com/content/CVPR2021/html/She_Dive_Into_Ambiguity_Latent_Distribution_Mining_and_Pairwise_Uncertainty_Estimation_CVPR_2021_paper.html}
\BIBentrySTDinterwordspacing

\bibitem{wu2023lanet}
\BIBentryALTinterwordspacing
Z.~Wu and J.~Cui, ``{LA-Net}: Landmark-aware learning for reliable facial expression recognition under label noise,'' \emph{Proceedings of the IEEE/CVF International Conference on Computer Vision}, vol. N/A, no. N/A, pp. 20\,698--20\,707, 2023. [Online]. Available: \url{https://openaccess.thecvf.com/content/ICCV2023/html/Wu_LA-Net_Landmark-Aware_Learning_for_Reliable_Facial_Expression_Recognition_under_Label_ICCV_2023_paper.html}
\BIBentrySTDinterwordspacing

\bibitem{lee2025nlafer}
\BIBentryALTinterwordspacing
J.~Lee, Y.~Choi, H.~Kim, I.-J. Kim, and G.~P. Nam, ``Navigating label ambiguity for facial expression recognition in the wild,'' \emph{Proceedings of the AAAI Conference on Artificial Intelligence}, vol.~39, no.~4, pp. 4517--4525, 2025. [Online]. Available: \url{https://ojs.aaai.org/index.php/AAAI/article/view/32476}
\BIBentrySTDinterwordspacing

\bibitem{huang2022hcpex}
\BIBentryALTinterwordspacing
C.-C. Huang, E.~T. Rolls, J.~Feng, and C.-P. Lin, ``An extended human connectome project multimodal parcellation atlas of the human cortex and subcortical areas,'' \emph{Brain Structure and Function}, vol. 227, no.~3, pp. 763--778, 2022. [Online]. Available: \url{https://doi.org/10.1007/s00429-021-02421-6}
\BIBentrySTDinterwordspacing

\bibitem{cortes1995support}
\BIBentryALTinterwordspacing
C.~Cortes and V.~Vapnik, ``Support-vector networks,'' \emph{Machine Learning}, vol.~20, no.~3, pp. 273--297, 1995. [Online]. Available: \url{https://doi.org/10.1007/BF00994018}
\BIBentrySTDinterwordspacing

\bibitem{breiman2017classification}
\BIBentryALTinterwordspacing
L.~Breiman, J.~H. Friedman, R.~A. Olshen, and C.~J. Stone, \emph{Classification and Regression Trees}.\hskip 1em plus 0.5em minus 0.4em\relax Boca Raton, FL: Chapman and Hall/CRC, 2017. [Online]. Available: \url{https://doi.org/10.1201/9781315139470}
\BIBentrySTDinterwordspacing

\bibitem{breiman2001random}
\BIBentryALTinterwordspacing
L.~Breiman, ``Random forests,'' \emph{Machine Learning}, vol.~45, no.~1, pp. 5--32, 2001. [Online]. Available: \url{https://doi.org/10.1023/A:1010933404324}
\BIBentrySTDinterwordspacing

\bibitem{rumelhart1986learning}
\BIBentryALTinterwordspacing
D.~E. Rumelhart, G.~E. Hinton, and R.~J. Williams, ``Learning representations by back-propagating errors,'' \emph{Nature}, vol. 323, no. 6088, pp. 533--536, 1986. [Online]. Available: \url{https://doi.org/10.1038/323533a0}
\BIBentrySTDinterwordspacing

\end{thebibliography}

\end{document}